\pdfoutput=1
\PassOptionsToPackage{table}{xcolor}
\PassOptionsToPackage{expansion=false}{microtype}
\documentclass[sigconf,nonacm,balance=false]{acmart}

\setcopyright{none}
\usepackage{booktabs}
\usepackage{amsmath}
\usepackage{bbm}
\usepackage{nicefrac}
\usepackage{makecell}
\usepackage{array}
\usepackage{multirow}
\usepackage{tabularx}
\usepackage{subcaption}
\usepackage{enumitem}
\usepackage{tikz}
\usetikzlibrary{positioning, arrows.meta, shapes.geometric, calc, backgrounds,
shadows, decorations.pathreplacing}

\newcounter{rowidx}

\microtypesetup{protrusion=true, expansion=false}

\author{Chun Hin (Angus) Cheung}
\affiliation{%
\institution{Carnegie Mellon University} \city{Pittsburgh, PA} \country{USA} }
\email{angusc@andrew.cmu.edu}

\author{Guanqiao Feng}
\affiliation{%
\institution{Carnegie Mellon University} \city{Pittsburgh, PA} \country{USA} }
\email{georgefe@andrew.cmu.edu}

\author{Shravanth Srinivas}
\affiliation{%
\institution{Carnegie Mellon University} \city{Pittsburgh, PA} \country{USA} }
\email{shravans@andrew.cmu.edu}

\author{Bhiksha Ramakrishnan}
\affiliation{%
\institution{Carnegie Mellon University} \city{Pittsburgh, PA} \country{USA} }
\email{bhiksha@cs.cmu.edu}

\title{Adverse Selection and Fill Timing in Limit Orders: A Dynamic Competing-Risks Framework}


\begin{document}

\begin{abstract}
Passive limit order execution exposes traders to adverse selection: informed counterparties fill orders just before unfavorable price moves. Prior work models fill timing or toxicity separately, and dominant Transformer-based approaches incur $O(L^{2})$ re-evaluation cost prohibitive for live order management. We present a dynamic competing-risks survival framework that jointly models when an order fills and whether the fill will be adversely selected, re-evaluating both as the limit order book updates. Within this framework, we compare four sequence encoders---GRU, Transformer, GRU-Transformer, and Mamba. All improve fill-timing discrimination substantially over an uninformed baseline, while toxicity detection proves horizon-dependent: gains are large at short markout horizons and vanish where a long horizon coincides with a scarce toxic class. No encoder leads on both objectives. The linear-time Mamba encoder is the strongest operational candidate: it is fastest at the small batch sizes characteristic of live order management, and in a passive-order backtest it delivers the largest reduction in toxic cost.
\end{abstract}

\maketitle

\section{Introduction}
Adverse selection---whereby informed traders exploit informational advantages at the expense of liquidity providers---is a foundational concern in market microstructure theory~\cite{kyle1985, glosten1985}. In high-frequency trading (HFT), minimizing execution costs requires limit orders, which rest at a specified price until filled or canceled, rather than market orders, which execute immediately but cross the spread. Because limit orders passively wait for a counterparty, they are exposed to adverse selection: execution by an informed trader just before prices move unfavorably. Optimal trading therefore requires predicting both \textit{when} an order will execute and its \textit{quality}. We frame this as a survival analysis problem with two mutually exclusive terminal events---a \textbf{Favorable Fill}, executed with stable or favorable subsequent price movement, and a \textbf{Toxic Fill}, executed just before an adverse move---and show that the signature of informed order flow is detectable in real-time LOB dynamics via sequence models, enabling strategies to proactively cancel vulnerable orders.

We make the following contributions:
\begin{enumerate}
    \item \textbf{Dynamic Joint Modeling of Execution and Toxicity:} We jointly model \textit{when} an order fills and \textit{whether} it will be adversely selected as a competing-risks survival problem re-evaluated as the book updates, enabling hold-or-cancel decisions at a configurable cadence.
    \item \textbf{SSM Application for LOB Data:} We adapt the Mamba architecture~\cite{gu2023} to continuous LOB streams, capturing long-range microstructure dynamics at $\mathcal{O}(L)$ cost.
\end{enumerate}

\section{Related Work}

\paragraph{Modeling Execution and Adverse Selection.} 
Classical microstructure treats limit order execution \cite{lo2002} and adverse selection \cite{foucault1999} as isolated parametric problems, and while deep learning has improved LOB representations and directional prediction \cite{zhang2019}, execution models still largely decouple timing from outcome quality: recent methods estimate fill probabilities via binary classification \cite{maglaras2022} or time-to-fill via standard survival analysis \cite{arroyo2024}, without penalizing adverse selection. We bridge this gap by modeling execution time and outcome toxicity as mutually exclusive competing risks.

\paragraph{Longitudinal Competing Risks.} 
Beyond broad advances in deep survival analysis, including the static competing-risks model DeepHit~\cite{lee2018}, we draw specifically on clinical statistics, where longitudinal competing-risks models update patient profiles as new covariates arrive \cite{lee2020}. Limit orders analogously ``survive'' in the book while facing two terminal events---favorable execution or a toxic fill---so a dynamic multi-event framework like Dynamic-DeepHit \cite{lee2020} supports re-evaluation as LOB states evolve.

\paragraph{Overcoming Latency Bottlenecks.}
Frequent risk updating requires low-latency inference, but Transformers, common in the LOB literature \cite{zhang2019, arroyo2024}, incur quadratic complexity. We therefore leverage State Space Models (SSMs) like Mamba \cite{gu2023}, which scale linearly. Mamba has been applied to stock-level forecasting \cite{shi2024}, but its use for LOB data and survival modeling of order-flow events remains limited, and we are not aware of prior work combining it with competing-risks survival analysis for low-latency processing of time-varying covariates.

\section{Problem Formulation}
\subsection{Preliminaries}

\paragraph{Survival analysis and markouts.}
Survival analysis models time-to-event data where subjects either experience the event at time $T$ or are \textit{right-censored}, via the \textit{survival function} $S(t) = \mathbb{P}(T > t)$ and \textit{hazard} $\lambda(t)$. Under \textit{competing risks}~\cite{wolbers2014}---mutually exclusive terminal events---$S(t)$ is replaced by a per-cause \textit{Cumulative Incidence Function} (CIF) $\mathcal{F}_k(t)$, the probability that event $k$ occurs by $t$ in the presence of competitors (CIFs sum to at most one). A \textit{markout}~\cite{oomen2019} measures whether a fill was favorable in hindsight by observing the mid-price move over a subsequent horizon $W$: a negative markout signals \textit{adverse selection}, letting us label each fill favorable or toxic in a principled, stock-specific way.

\subsection{Competing Risks Survival Framework}

We model limit order execution as a competing risks problem with continuous time-to-event $T$ and cause $E \in \{1, \dots, K\}$, where $K=2$ (1: favorable, 2: toxic). Orders are right-censored at $T_{\max}$ or at the end of the sampling period. Let $\mathcal{X}^i$ denote the LOB feature vector for order $i$ from the most recent LOB update at $T=0$. The cause-specific hazard,
\begin{equation}
    \lambda_k(t \mid \mathcal{X}^i) = \lim_{\Delta t \to 0}
    \frac{\mathbb{P}(t \leq T < t + \Delta t,\, E = k \mid T \geq t,\,
    \mathcal{X}^i)}{\Delta t},
\end{equation}
integrated over all causes, gives the survival function and CIF~\cite{wolbers2014}:
\begin{align}
    S(t \mid \mathcal{X}^i) &= \exp\!\left( - \int_{0}^{t} \sum_{k=1}^{K}
    \lambda_k(s \mid \mathcal{X}^i) \, ds \right), \\
    \mathcal{F}_k(t \mid \mathcal{X}^i) &= \int_{0}^{t} \lambda_k(s \mid
    \mathcal{X}^i)\, S(s \mid \mathcal{X}^i) \, ds.
\end{align}
Time is discretized into $B$ quantile-based bins over $[0, T_{\max}]$ with boundaries $t_b = F^{-1}(b/B)$, $F^{-1}$ the empirical CDF inverse of order lifetimes, concentrating resolution where fill activity is densest. The model outputs a discrete PMF $o_{k,b}^i$ with CIF $\hat{\mathcal{F}}_k(t_b \mid \mathcal{X}^i) = \sum_{j=1}^{b} o_{k,j}^i$; at each LOB update $\mathcal{X}^i$ is refreshed and both CIFs re-evaluated until the order fills.

\subsection{Defining Competing Risks---Favorable Versus Toxic Fills}

For a simulated order $i$ executed at $t_i$ with direction $s_i \in \{+1,-1\}$, the \textit{markout} at horizon $h$ is the signed mid-price return in basis points,
\begin{equation}
    \mathrm{MO}_i(h) = s_i \cdot 10^4 \cdot
    \frac{p_{\text{mid},t_i+h} - p_{\text{mid},t_i}}{p_{\text{mid},t_i}}.
\end{equation}
with $p_{\text{mid},t} = (p^{(b)}_{1,t} + p^{(a)}_{1,t})/2$. Orders are evaluated at a stock-specific horizon $W$, the earliest horizon at which the mean signed markout reaches 90\% of its long-run terminal value (matching sign) in the training period\footnote{$W$ is selected from $\{1, 10, 50, 100, 200, 500, 1{,}000, 2{,}000, 5{,}000, 10{,}000, 30{,}000, 60{,}000\}$ milliseconds.}, following the \textit{price signatures} literature~\cite{oomen2019}. Since a resting limit order captures a discount of half the spread, we measure toxicity against the half-spread at execution:
\begin{align}
    \text{label}_i &= \begin{cases}
        \textsc{Toxic\_Fill} & \text{if } \mathrm{MO}_i(W) \leq -10^4 \cdot \frac{p^{(a)}_{1,t_i} -
    p^{(b)}_{1,t_i}}{2\,p_{\text{mid},t_i}}, \\
        \textsc{Favorable\_Fill} & \text{otherwise.}
    \end{cases}
\end{align}
A \textsc{Toxic\_Fill} indicates adverse selection has erased the captured half-spread discount, yielding a loss.

\section{Model Architecture}
\subsection{Dynamic-DeepHit Framework for Limit Order Execution}
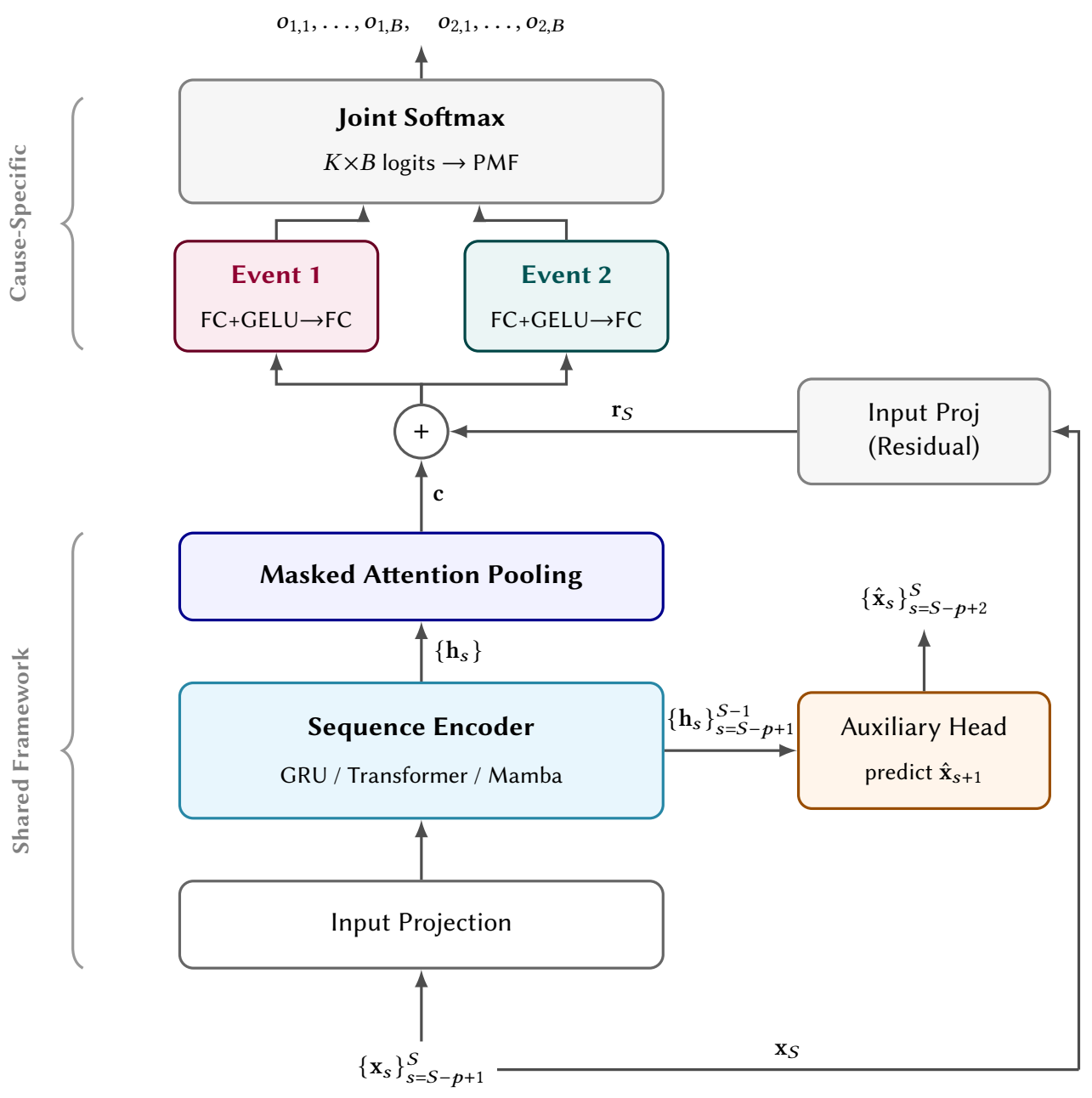
\begin{figure}[htbp]
\centering
\resizebox{\columnwidth}{!}{%
\begin{tikzpicture}[
    font=\sffamily\small,
    >=latex,
    box/.style={
        draw=black!60, rounded corners=4pt, thick,
        align=center, inner sep=8pt,
        minimum width=5cm, minimum height=0.9cm,
        fill=white},
    encbox/.style={box, fill=cyan!8, draw=cyan!60!black, minimum height=1.4cm},
    attnbox/.style={box, fill=blue!5, draw=blue!55!black},
    resbox/.style={
        draw=black!50, rounded corners=4pt, thick,
        fill=gray!6, align=center, inner sep=7pt,
        minimum width=2.6cm, minimum height=0.85cm},
    auxbox/.style={
        draw=orange!60!black, rounded corners=4pt, thick,
        fill=orange!8, align=center, inner sep=7pt,
        minimum width=2.6cm, minimum height=1.2cm},
    headbox/.style={
        draw=black!55, rounded corners=4pt, thick,
        align=center, inner sep=7pt,
        minimum width=2.1cm, minimum height=1.1cm},
    smbox/.style={box, fill=gray!7, draw=black!50},
    circ/.style={circle, draw=black!65, thick, fill=white,
        inner sep=0pt, minimum size=0.55cm},
    arr/.style={->, thick, draw=black!70},
    lbl/.style={font=\footnotesize\sffamily},
]
 
\node[lbl] (input) at (0, 0)
    {$\{\mathbf{x}_s\}_{s=S-p+1}^{S}$};
\node[box] (inproj) at (0, 1.5)
    {Input Projection};
\node[encbox] (enc) at (0, 3.3)
    {\textbf{Sequence Encoder}\\[4pt]
     {\footnotesize GRU / Transformer / Mamba}};
\node[attnbox] (attn) at (0, 5.1)
    {\textbf{Masked Attention Pooling}};
\node[circ] (plus) at (0, 6.6) {$+$};
\node[headbox, fill=purple!8, draw=purple!55!black]
    (h1) at (-1.5, 8.0)
    {\textbf{\color{purple!75!black}Event 1}\\[3pt]
     {\footnotesize FC+GELU$\to$FC}};
\node[headbox, fill=teal!8, draw=teal!55!black]
    (h2) at (1.5, 8.0)
    {\textbf{\color{teal!65!black}Event 2}\\[3pt]
     {\footnotesize FC+GELU$\to$FC}};
\node[smbox] (sm) at (0, 9.6)
    {\textbf{Joint Softmax}\\[3pt]
     {\footnotesize $K{\times}B$ logits $\to$ PMF}};
\node[lbl] (out) at (0, 10.8)
    {$o_{1,1},\ldots,o_{1,B},\quad o_{2,1},\ldots,o_{2,B}$};
 
\node[auxbox] (aux) at (5.2, 3.3)
    {Auxiliary Head\\[3pt]{\footnotesize predict $\hat{\mathbf{x}}_{s+1}$}};
\node[lbl] (auxout) at (5.2, 4.85)
    {$\{\hat{\mathbf{x}}_s\}_{s=S-p+2}^{S}$};
\node[resbox] (resproj) at (5.2, 6.6)
    {Input Proj\\(Residual)};
 
\draw[arr] (input) -- (inproj);
\draw[arr] (inproj) -- (enc);
\draw[arr] (enc) -- (attn)
    node[midway, right, lbl] {$\{\mathbf{h}_s\}$};
\draw[arr] (attn) -- (plus)
    node[midway, right, lbl] {$\mathbf{c}$};
\draw[arr] (plus.north) -- ++(0,0.2) -| (h1.south);
\draw[arr] (plus.north) -- ++(0,0.2) -| (h2.south);
\draw[arr] (h1.north) -- ++(0,0.2) -| ([xshift=-0.6cm]sm.south);
\draw[arr] (h2.north) -- ++(0,0.2) -| ([xshift=0.6cm]sm.south);
\draw[arr] (sm) -- (out);
 
\coordinate (Rrail_bot) at (6.8, 0);
\coordinate (Rrail_top) at (6.8, 6.6);
\draw[thick, draw=black!70] (input.east) -- (Rrail_bot)
    node[pos=0.5, above, lbl] {$\mathbf{x}_S$};
\draw[arr] (Rrail_bot) -- (Rrail_top) -- (resproj.east);
\draw[arr] (resproj.west) -- (plus.east)
    node[midway, above, lbl] {$\mathbf{r}_S$};
 
\draw[arr] (enc.east) -- (aux.west)
    node[pos=0.5, above, lbl] {$\{\mathbf{h}_s\}_{s=S-p+1}^{S-1}$};
\draw[arr] (aux.north) -- (auxout.south);
 
\coordinate (braceA_bot) at (-3.5, 1.05);
\coordinate (braceA_top) at (-3.5, 5.55);
\draw[decorate, decoration={brace, amplitude=6pt}, thick, black!40]
    (braceA_bot) -- (braceA_top);
\node[font=\footnotesize\bfseries\sffamily, text=black!50, rotate=90]
    at (-4.15, 3.3) {Shared Framework};
 
\coordinate (braceB_bot) at (-3.5, 7.45);
\coordinate (braceB_top) at (-3.5, 10.05);
\draw[decorate, decoration={brace, amplitude=6pt}, thick, black!40]
    (braceB_bot) -- (braceB_top);
\node[font=\footnotesize\bfseries\sffamily, text=black!50, rotate=90]
    at (-4.15, 8.75) {Cause-Specific};
 
\end{tikzpicture}
}
\caption{Dynamic-DeepHit architecture. The central spine carries the input
through projection, the sequence encoder, and masked attention pooling
($\mathbf{c}$); the left rail carries the residual projection of the latest
step $\mathbf{x}_S$, added at the $+$ node before the cause-specific heads.}
\label{fig:architecture}
\end{figure}

We instantiate our framework following Dynamic-DeepHit~\cite{lee2020} as a shared sequence encoder feeding cause-specific discrete-time event heads (\textbf{Figure~\ref{fig:architecture}}), evaluating four encoder families---GRU~\cite{cho2014}, Transformer~\cite{vaswani2017}, GRU$\rightarrow$Transformer, and Mamba~\cite{gu2023}---within it.

\textbf{Shared Encoder Subnetwork:} At evaluation step $S$, the LOB sequence $\{\mathbf{x}_s\}_{s=S-p+1}^{S}$ over a lookback of $p{=}500$ snapshots is linearly projected and encoded to hidden states $\{\mathbf{h}_s\}_{s=S-p+1}^{S}$; an auxiliary head predicts next-step features $\{\hat{\mathbf{x}}_s\}_{s=S-p+2}^{S}$ from $\{\mathbf{h}_s\}_{s=S-p+1}^{S-1}$. In parallel, $\mathbf{x}_S$ is projected to a residual $\mathbf{r}_S$ querying masked attention pooling over $\{\mathbf{h}_s\}$ to yield context $\mathbf{c}$; the combined $\mathbf{c} + \mathbf{r}_S$ is routed to the cause-specific subnetworks.

\textbf{Cause-Specific Subnetworks:} $\mathbf{c} + \mathbf{r}_S$ feeds $K{=}2$ independent FC+GELU heads for \textsc{Favorable\_Fill} ($k{=}1$) and \textsc{Toxic\_Fill} ($k{=}2$), each producing $B$ bin logits. The $K{\times}B$ logits pass through a joint softmax and are cumulatively summed to give each CIF.

\subsection{Optimization Objective}

Adapted from \citeauthor{lee2020}~\cite{lee2020}, our total loss $\mathcal{L}_{\text{total}} = \mathcal{L}_1 + \alpha\mathcal{L}_2 + \beta\mathcal{L}_3$ combines a negative log-likelihood ($\mathcal{L}_1$), an event-specific ranking loss ($\mathcal{L}_2$), and an auxiliary next-step covariate prediction loss ($\mathcal{L}_3$), with scaling factors $\alpha,\beta$. Order-level weighting prevents long-lived orders from dominating: with $L^i$ the sequence length of order $i$ and lookback $p$, each order has $V^i = L^i - p + 1$ valid steps, and averaging across $S \in \{p, \dots, L^i\}$ ensures each order contributes $1/N$.

Let $o_{k,b}^{i,S}$ be the output PMF, $\tau_S^i \in \{1,\dots,B\}$ the target remaining time bin at $S$, and $k_S^i \in \{0,\dots,K\}$ the observed terminal event ($k_S^i = 0$: censored); we index by $S$ because censored orders may become uncensored once their remaining time falls below $T_{\max}$. $\mathcal{L}_1$ penalizes wrong predictions and maximizes censored-order survival:
\begin{align}
    \mathcal{L}_1 = - \frac{1}{N} \sum_{i=1}^{N} \frac{1}{V^i} \sum_{S=p}^{L^i}
    &\Big[ \mathbbm{1}(k_S^i \neq 0) \log(o_{k_S^i, \tau_S^i}^{i,S}) \nonumber\\
    &+ \mathbbm{1}(k_S^i = 0) \log \!\left( 1 - \sum_{k=1}^{K} \sum_{b=1}^{\tau_S^i}
    o_{k,b}^{i,S} \right) \Big].
\end{align}

The first term rewards mass on the correct (cause, bin) pair for observed fills; the second rewards low cumulative incidence for orders still unfilled at their horizon. To maintain dynamic risk ordering, $\mathcal{L}_2$ penalizes misranked pairs $(i,j)$ using orderability indicator $A_{k,i,j}^S = \mathbbm{1}(k_S^i = k, \tau_S^i < \tau_S^j)$:
\begin{align}
    \mathcal{L}_2 = \frac{1}{N} \sum_{i=1}^{N} \frac{1}{V^i}
    &\sum_{S=p}^{L^i} \sum_{k=1}^{K} \sum_{j \neq i} A_{k,i,j}^S \nonumber\\
    &\times \exp \!\left(
    - \frac{\hat{\mathcal{F}}_k(\tau_S^i \mid \mathcal{X}_S^i) -
    \hat{\mathcal{F}}_k(\tau_S^i \mid \mathcal{X}_S^j)}{\sigma} \right).
    \label{eq:l2}
\end{align}
where $\sigma$ is a bandwidth scaling factor. Finally, $\mathcal{L}_3$ regularizes the recurrent state via next-step LOB feature prediction across internal sequence steps: with target features $\mathbf{x}_{s+1}^i \in \mathbb{R}^D$, prediction $\hat{\mathbf{x}}_{s+1,S}^i$ from step $s \in [S-p+1,S]$, mask indicator $v_{s,S}^i = m_s^i \land m_{s+1}^i$, and total valid transitions $W^i = \sum_{S=p}^{L^i-1} \sum_{s=S-p+1}^{S} v_{s,S}^i$, the MSE loss is:
\begin{equation}
    \mathcal{L}_3 = \frac{1}{N} \sum_{i=1}^{N} \frac{1}{W^i}
    \sum_{S=p}^{L^i} \sum_{s=S-p+1}^{S-1} v_{s,S}^i \left(
    \frac{1}{D} \| \hat{\mathbf{x}}_{s+1,S}^i - \mathbf{x}_{s+1}^i \|_2^2
    \right),
\end{equation}
where $D$ is the feature dimensionality; the constant bid/ask side and mask are excluded from the prediction target. This keeps the hidden state from discarding order-book features that carry short-term market-dynamic information but are not immediately predictive of fill outcomes.

\section{Experimental Setup}
\subsection{Dataset Generation Process}

We construct the dataset from Databento NASDAQ ITCH MBO data~\cite{databento2025}---nanosecond-precision order-level updates (add, cancel, modify, fill) over liquid stocks spanning October--December 2025 (62 trading days). Key metrics and fill distributions are in \textbf{Table~\ref{tab:stock_characteristics}}.

\paragraph{LOB representation.}
Each snapshot is a 20-dimensional vector interleaving prices and volumes across the best five levels, $\{p^{(a)}_l, v^{(a)}_l, p^{(b)}_l, v^{(b)}_l\}_{l=1}^{5}$, with zero-padding for missing levels. We additionally extract 13 heuristic toxicity features, with auxiliary inputs comprising order side, inter-snapshot intervals, and queue position (see \textbf{\S\ref{app:toxicity_features}}); full representation ablations are in \textbf{\S\ref{app:ablation_representation}}. To maintain consistent sampling across varying market speeds, snapshots are extracted every $M{=}15$ consecutive messages rather than at fixed time intervals.

\paragraph{Order simulation and labeling.}
Historical order data do not reveal whether, when, or with what toxicity canceled orders would have executed had they remained in the book. To estimate such counterfactual outcomes, we simulate passive placements without cancellation on the reconstructed book, replaying the MBO stream to maintain exact queue state, sampling 500 entry timestamps uniformly over 10:00--15:30~ET, and inserting a unit-size virtual order at both the best bid and ask---62,000 simulated orders per asset.\footnote{The first/last 30 minutes are excluded to avoid open/close microstructure effects; November 28 and December 24 are excluded as early-close sessions.} Orders are tracked under zero market impact with strict queue priority; execution is declared at the first time $t_i^\star$ such that queue-ahead volume depletes to zero. Unfilled orders and those exceeding $T_{\max}$ are labeled \textsc{Censored} ($k=0$). We apply a chronological 70/15/15\% train/validation/test split at day boundaries (43/10/9 trading days), with LOB features Z-score normalized using the training set only.

\begin{table}[htbp]
\caption{Characteristics of selected stocks. Price, volatility, and volume data sourced from Yahoo Finance~\cite{yahoofinance2025}. Fav.\% and Toxic\% are shares of all simulated orders; the remainder did not fill within $T_{\max}$ and are censored.}
\label{tab:stock_characteristics}
\resizebox{\columnwidth}{!}{%
\begin{tabular}{lcccccccc}
\toprule
Stock & Sector & Avg Price & Volatility & Avg Vol (M) & $W$ (ms) & Fav.\% & Toxic\% \\
\midrule
AAPL & Technology         & 268.40 & 0.18 & 45.59  & 10       & 80.13 & 19.85 \\
COST & Consumer Def.      & 906.88 & 0.18 & 2.60   & 30{,}000 & 82.46 & 17.39 \\
CRM  & Technology         & 248.25 & 0.32 & 8.27   & 10{,}000 & 85.55 & 14.45 \\
CSCO & Technology         & 74.16  & 0.23 & 20.70  & 10       & 46.74 & 53.11 \\
GILD & Healthcare         & 121.51 & 0.23 & 7.21   & 5{,}000 & 81.41 & 18.57     \\
INTC & Technology         & 37.77  & 0.50 & 92.74  & 50       & 42.15 & 57.68 \\
ISRG & Healthcare         & 531.84 & 0.36 & 2.05   & 60{,}000 & 80.41 & 19.47 \\
LCID & Consumer Cyc.      & 16.06  & 0.61 & 8.65   & 10{,}000 & 51.11 & 48.48 \\
MSFT & Technology         & 501.40 & 0.19 & 22.68  & 10       & 91.87 & 8.11  \\
RXRX & Healthcare         & 4.97   & 0.90 & 41.79  & 2{,}000  & 32.36 & 64.85 \\
SBUX & Consumer Cyc.      & 84.36  & 0.30 & 9.76   & 10       & 71.42 & 28.52 \\
WMT  & Consumer Def.      & 107.31 & 0.23 & 18.60  & 1        & 60.76 & 39.19 \\
\bottomrule
\end{tabular}%
}
\end{table}

\subsection{Evaluation Metrics}
\label{sec:evaluation_metrics}
We evaluate calibration via the time-dependent Brier score ($\text{BS}^{td}$) \cite{graf1999}, discrimination via the time-dependent C-index ($C^{td}$) \cite{antolini2005}, and classification via PR-AUC. Since censoring is strictly administrative at $T_{\max}$, our estimators are equivalent to IPCW estimators except for rare orders terminated at the end of the sampling period. Each valid evaluation step across all $N$ orders is a distinct prediction instance ($M$ total), with instance $i$ from an order with $V^i$ valid steps weighted $w^i = 1/V^i$ to prevent domination by long-lived orders.

\paragraph{Time-Dependent Brier Score.} The step-conditioned Brier score is a weighted MSE between predicted CIF and outcome for risk $k$ at remaining time $t$; its integral (IBS) summarizes calibration over $[0, T_{\max}]$:
\begin{align}
    \text{IBS}_k &= \frac{1}{T_{\max}} \int_{0}^{T_{\max}} \text{BS}_k^{td}(t) \, dt, \nonumber\\
    \text{BS}_k^{td}(t) &= \frac{\sum_{i=1}^{M} w^i \left[ \hat{\mathcal{F}}_k(t \mid \mathcal{X}^i) - \mathbbm{1}(\tau^i \leq t,\, k^i = k) \right]^2}{\sum_{i=1}^{M} w^i}.
\end{align}

\paragraph{Dynamic Concordance Index.}
We adapt the Antolini $C^{td}$ index to dynamic trajectory data across all valid steps: with orderability indicator $A_{k,i,j}^S$ from~\eqref{eq:l2} and total comparable-pair weight $W_k = \sum_{i=1}^N \sum_{j \neq i} \sum_{S=p}^{L^i} w^i w^j A_{k,i,j}^S$,
\begin{equation}
\begin{aligned}
    \mathcal{C}^{td}_k &= \frac{1}{W_k} \sum_{i=1}^N \sum_{j \neq i} \sum_{S=p}^{L^i}
       w^i w^j A_{k,i,j}^S \\
    &\quad \times \bigg[ \mathbbm{1}\!\left(
        \hat{\mathcal{F}}_k(\tau_S^i \mid \mathcal{X}_S^i) >
        \hat{\mathcal{F}}_k(\tau_S^i \mid \mathcal{X}_S^j) \right) \\
    &\qquad + \tfrac{1}{2} \mathbbm{1}\!\left(
        \hat{\mathcal{F}}_k(\tau_S^i \mid \mathcal{X}_S^i) =
        \hat{\mathcal{F}}_k(\tau_S^i \mid \mathcal{X}_S^j) \right) \bigg]
\end{aligned}
\end{equation}
with both predicted CIFs evaluated at the anchor horizon $\tau_S^i$ of the earlier-occurring order.

\paragraph{Terminal State Classification.} Under class imbalance, $\arg\max$ over terminal CIFs biases toward the majority; we instead report threshold-independent PR-AUC on terminal CIFs with positive being \textsc{Toxic\_Fill}:
\begin{equation}
    \text{PR-AUC} = \int_{0}^{1} P(r, \mathbf{w}) \, dr,
\end{equation}
with $P(r, \mathbf{w})$ the precision at recall $r$ under instance weights $w^i$.

We also report class-weighted IBS and $C^{td}$, aggregating $k=1$ and $k=2$ by prevalence. Class-weighted $C^{td}$ and PR-AUC are \emph{co-primary} because they map to two trader archetypes: a directional trader resting one order faces a binary cancel-or-hold decision under imbalance (PR-AUC), while a market maker quoting both sides must rank adverse-selection risk across resting orders ($C^{td}$).

\subsection{Model Implementations \& Hyperparameter Tuning}

We implement four sequence encoders: (1) GRU, (2) Transformer, (3) GRU-Transformer, (4) Mamba as shown in \textbf{Table~\ref{tab:model_table}}.

\begin{table}[htbp]
\caption{Sequence encoders evaluated in experiments.}
\label{tab:model_table}
\resizebox{\columnwidth}{!}{%
\begin{tabular}{llcc}
\toprule
\textbf{Encoder} & \textbf{Core Architecture} & \textbf{Hidden Dim.} & \textbf{Params} \\
\midrule
GRU                & 2 GRU layers                              & 160 & 485,613 \\
Transformer        & 2 Encoder layers, 4 heads                 & 96  & 269,709 \\
GRU-Trans.     & 2 GRU $\to$ 1 Encoder (2 heads)           & 96  & 306,861 \\
Mamba              & 1 Mamba block                             & 144 & 284,997 \\
\bottomrule
\end{tabular}%
}
\end{table}
Each encoder wraps its core block(s) in a pre-norm LayerNorm and feeds hidden states to a shared attention-pooling layer; Transformer layers use learnable positional embeddings, which also bridge the two stages of the GRU--Transformer. Mamba's hardware-aware parallel scan attains $\mathcal{O}(L)$ complexity with time-step parallelism, against GRU's sequential $\mathcal{O}(L)$ and the Transformer's $\mathcal{O}(L^2)$ self-attention. All models share a decoder of cause-specific MLP heads emitting a discrete-time CIF over $B=30$ bins per event. They are implemented in PyTorch and trained on an NVIDIA Tesla V100-SXM2-32GB with AdamW, a 30-epoch cosine-annealing scheduler, and early stopping on validation loss (patience 6). Training and validation use a random 30\% subsample of orders capped at 100 steps each; the full set is retained at test time. Hyperparameter tuning is staged and applied concurrently across all four models: (i) loss weights $\alpha, \beta$, (ii) architecture, (iii) scheduler. Each stage ranks configurations by class-weighted $\mathcal{C}^{td}$ and PR-AUC on the validation set and selects the lowest average rank. Search spaces and selected configurations are in \textbf{\S\ref{app:hyperparameter_search}}.

Classical competing-risks estimators (cause-specific Cox, Fine--Gray) take a fixed covariate vector per subject, whereas each prediction instance here is a $500\times34$ LOB sequence. Flattening the lookback window gives $\sim$$10^4$ covariates per instance, an over-parameterized regime in which the coefficients are unidentified. We therefore use the uninformed baseline as the reference point and compare architectures within deep learning.

\section{Results and Analysis}

\subsection{Predictive Performance}

We evaluate dynamic prediction (refreshed as the order awaits a fill) against a training-prior uninformed baseline. Averaged across the twelve stocks, all four encoders improve temporal discrimination substantially (\(\mathcal{C}^{td}\): \(0.500 \rightarrow 0.786\)--\(0.808\)) and minority-class detection moderately (PR-AUC: \(0.330 \rightarrow 0.388\)--\(0.395\)), yet none dominates (\textbf{Table~\ref{tab:dynamic_heatmap_seeds}}).

\paragraph{Toxicity detection is bounded by markout horizon under imbalance.}
Fill-timing discrimination is uniform---every encoder exceeds the \(\mathcal{C}^{td}\) baseline on every stock---but toxicity detection is not. On GILD, ISRG, and COST no encoder reaches the prevalence prior, falling short by \(0.010\), \(0.015\), and \(0.019\) PR-AUC; CRM and MSFT gain only marginally (\(+0.013\), \(+0.021\)); the remaining seven gain \(0.035\) (RXRX) to \(0.206\) (SBUX). The separating condition is the \emph{conjunction} of a long horizon and a scarce toxic class, not either alone: LCID and RXRX carry long windows (\(10{,}000\), \(2{,}000\)\,ms) but toxic rates of \(48.5\%\) and \(64.9\%\), and both improve; AAPL and MSFT carry low toxic rates (\(19.9\%\), \(8.1\%\)) but \(10\)\,ms windows, and both improve. Both factors read mechanically: the dominant features (\texttt{time\_delta\_ms}, \texttt{queue\_position}; \S\ref{app:toxicity_features}) encode sub-second dynamics, which a \(60{,}000\)\,ms markout asks to carry information four orders of magnitude beyond their timescale, while a toxic rate below \(20\%\) starves the cause-specific head of gradient signal. Adverse selection is thus detectable at horizons commensurate with the input features' timescale; with twelve stocks we claim no threshold.

\paragraph{No encoder leads on both objectives.}
GRU--Transformer achieves the strongest temporal ranking (\(\mathcal{C}^{td}=0.808\)), ahead of GRU (\(0.793\)), Transformer (\(0.789\)), and Mamba (\(0.786\)); on PR-AUC, GRU, Transformer, and Mamba are statistically indistinguishable (\(0.395\), \(0.389\), \(0.389\), within one standard deviation of one another) with GRU--Transformer close behind (\(0.388\)), so the ordering inverts between the co-primary metrics. We can characterize this trade-off at the level of the loss, where we have adequate resolution: across the 25 Stage-1 loss-weight configurations (\S\ref{app:stage1_loss_weights}, Table~\ref{tab:stage1_results}), \(\mathcal{C}^{td}\) and PR-AUC rankings are inversely correlated (\(\rho = -0.802\), \(p<0.001\)), with \(\alpha\) raising weighted \(\mathcal{C}^{td}\) from \(0.617\) to \(0.691\) at \(\beta{=}0\) while PR-AUC falls from \(0.484\) to \(0.469\)---the ranking term \(\mathcal{L}_2\) behaving as designed, optimizing concordance at the expense of the likelihood term driving minority-class detection. Whether the same tension governs the \emph{architectural} ordering four encoders cannot establish: the GRU--Transformer \(\mathcal{C}^{td}\) lead (\(+0.015\)) is resolved against inter-seed deviations of \(0.002\)--\(0.010\), but the PR-AUC spread (\(0.388\)--\(0.395\)) is not. We report it as an underpowered observation and turn to operational criteria.

\paragraph{Calibration lags discrimination.}
The uninformed baseline attains a lower IBS (\(0.186\)) than any trained encoder (\(0.231\)--\(0.240\)). Part of this is expected---IBS does not penalize a model for failing to discriminate, so a flat hazard is trivially well-calibrated while carrying no information---but under a proper scoring rule a model discriminating at \(\mathcal{C}^{td}\approx0.80\) should not lose to a constant prior on average if it were also well calibrated; the direct reading is that the estimated CIFs are overconfident. This constrains use: the policy of \S\ref{sec:backtest} thresholds on the \emph{absolute} value of \(\hat{\mathcal{F}}_{\mathrm{tox}}\), so miscalibration makes \(\theta_{\mathrm{tox}}\) non-transferable across tickers and forces a per-pair search. Ranking-based results, depending only on the ordering of predicted incidences, are unaffected. Absolute-probability calibration of the cause-specific heads is therefore a limitation of the present model rather than of the framework.

\begin{table*}[t]
\centering
\caption{Per-stock dynamic prediction performance on the held-out test set, reported as mean~$\pm$~one standard deviation over 5 random seeds (the uninformed baseline is seed-independent). \textbf{Bold} denotes the best encoder per stock and metric. \textcolor{cyan!80}{\rule{0.7em}{0.7em}}~$\mathcal{C}^{td}$ (cyan,~$\uparrow$), \textcolor{orange!80}{\rule{0.7em}{0.7em}}~IBS (orange,~$\downarrow$), \textcolor{teal!80}{\rule{0.7em}{0.7em}}~PR-AUC (teal,~$\uparrow$).}
\label{tab:dynamic_heatmap_seeds}
\resizebox{\textwidth}{!}{%
\begin{tabular}{l    ccc    ccc    ccc    ccc    ccc}
\toprule
& \multicolumn{3}{c}{Uninformed Baseline}
& \multicolumn{3}{c}{GRU}
& \multicolumn{3}{c}{Transformer}
& \multicolumn{3}{c}{GRU-Transformer}
& \multicolumn{3}{c}{Mamba}
\\
\cmidrule(lr){2-4}
\cmidrule(lr){5-7}
\cmidrule(lr){8-10}
\cmidrule(lr){11-13}
\cmidrule(lr){14-16}
Stock    & $\mathcal{C}^{td}$$\uparrow$    & IBS$\downarrow$    & PR-AUC$\uparrow$    & $\mathcal{C}^{td}$$\uparrow$    & IBS$\downarrow$    & PR-AUC$\uparrow$    & $\mathcal{C}^{td}$$\uparrow$    & IBS$\downarrow$    & PR-AUC$\uparrow$    & $\mathcal{C}^{td}$$\uparrow$    & IBS$\downarrow$    & PR-AUC$\uparrow$    & $\mathcal{C}^{td}$$\uparrow$    & IBS$\downarrow$    & PR-AUC$\uparrow$ \\
\midrule
\multicolumn{16}{l}{\textit{Technology}} \\
\midrule
AAPL
    & \cellcolor{cyan!0}0.500
    & \cellcolor{orange!60}\textbf{0.172}
    & \cellcolor{teal!0}0.200
    & \cellcolor{cyan!45}0.595\,{\tiny$\pm$0.010}
    & \cellcolor{orange!0}0.260\,{\tiny$\pm$0.007}
    & \cellcolor{teal!60}\textbf{0.278}\,{\tiny$\pm$0.014}
    & \cellcolor{cyan!42}0.590\,{\tiny$\pm$0.018}
    & \cellcolor{orange!3}0.255\,{\tiny$\pm$0.006}
    & \cellcolor{teal!46}0.261\,{\tiny$\pm$0.026}
    & \cellcolor{cyan!60}\textbf{0.628}\,{\tiny$\pm$0.015}
    & \cellcolor{orange!11}0.243\,{\tiny$\pm$0.005}
    & \cellcolor{teal!40}0.252\,{\tiny$\pm$0.030}
    & \cellcolor{cyan!37}0.579\,{\tiny$\pm$0.018}
    & \cellcolor{orange!7}0.250\,{\tiny$\pm$0.009}
    & \cellcolor{teal!50}0.265\,{\tiny$\pm$0.027} \\
CRM
    & \cellcolor{cyan!0}0.500
    & \cellcolor{orange!60}\textbf{0.117}
    & \cellcolor{teal!0}0.138
    & \cellcolor{cyan!59}0.976\,{\tiny$\pm$0.009}
    & \cellcolor{orange!4}0.216\,{\tiny$\pm$0.016}
    & \cellcolor{teal!33}0.145\,{\tiny$\pm$0.009}
    & \cellcolor{cyan!59}0.971\,{\tiny$\pm$0.019}
    & \cellcolor{orange!0}0.222\,{\tiny$\pm$0.016}
    & \cellcolor{teal!60}\textbf{0.151}\,{\tiny$\pm$0.011}
    & \cellcolor{cyan!60}\textbf{0.982}\,{\tiny$\pm$0.005}
    & \cellcolor{orange!7}0.210\,{\tiny$\pm$0.039}
    & \cellcolor{teal!29}0.145\,{\tiny$\pm$0.007}
    & \cellcolor{cyan!57}0.959\,{\tiny$\pm$0.009}
    & \cellcolor{orange!4}0.215\,{\tiny$\pm$0.014}
    & \cellcolor{teal!19}0.142\,{\tiny$\pm$0.004} \\
CSCO
    & \cellcolor{cyan!0}0.500
    & \cellcolor{orange!0}0.246
    & \cellcolor{teal!0}0.527
    & \cellcolor{cyan!60}\textbf{0.781}\,{\tiny$\pm$0.017}
    & \cellcolor{orange!36}0.243\,{\tiny$\pm$0.002}
    & \cellcolor{teal!60}\textbf{0.659}\,{\tiny$\pm$0.010}
    & \cellcolor{cyan!55}0.757\,{\tiny$\pm$0.030}
    & \cellcolor{orange!29}0.244\,{\tiny$\pm$0.002}
    & \cellcolor{teal!51}0.639\,{\tiny$\pm$0.017}
    & \cellcolor{cyan!56}0.763\,{\tiny$\pm$0.032}
    & \cellcolor{orange!60}\textbf{0.241}\,{\tiny$\pm$0.000}
    & \cellcolor{teal!60}0.659\,{\tiny$\pm$0.010}
    & \cellcolor{cyan!47}0.718\,{\tiny$\pm$0.060}
    & \cellcolor{orange!9}0.245\,{\tiny$\pm$0.002}
    & \cellcolor{teal!56}0.649\,{\tiny$\pm$0.008} \\
INTC
    & \cellcolor{cyan!0}0.500
    & \cellcolor{orange!34}0.239
    & \cellcolor{teal!0}0.546
    & \cellcolor{cyan!58}0.670\,{\tiny$\pm$0.011}
    & \cellcolor{orange!8}0.240\,{\tiny$\pm$0.004}
    & \cellcolor{teal!60}\textbf{0.665}\,{\tiny$\pm$0.014}
    & \cellcolor{cyan!56}0.664\,{\tiny$\pm$0.017}
    & \cellcolor{orange!25}0.239\,{\tiny$\pm$0.002}
    & \cellcolor{teal!54}0.653\,{\tiny$\pm$0.012}
    & \cellcolor{cyan!60}\textbf{0.676}\,{\tiny$\pm$0.011}
    & \cellcolor{orange!60}\textbf{0.237}\,{\tiny$\pm$0.005}
    & \cellcolor{teal!56}0.656\,{\tiny$\pm$0.017}
    & \cellcolor{cyan!53}0.655\,{\tiny$\pm$0.016}
    & \cellcolor{orange!0}0.241\,{\tiny$\pm$0.004}
    & \cellcolor{teal!49}0.643\,{\tiny$\pm$0.039} \\
MSFT
    & \cellcolor{cyan!0}0.500
    & \cellcolor{orange!60}\textbf{0.094}
    & \cellcolor{teal!0}0.095
    & \cellcolor{cyan!55}0.862\,{\tiny$\pm$0.026}
    & \cellcolor{orange!1}0.240\,{\tiny$\pm$0.014}
    & \cellcolor{teal!40}0.109\,{\tiny$\pm$0.010}
    & \cellcolor{cyan!59}0.888\,{\tiny$\pm$0.022}
    & \cellcolor{orange!0}0.243\,{\tiny$\pm$0.007}
    & \cellcolor{teal!42}0.110\,{\tiny$\pm$0.013}
    & \cellcolor{cyan!60}\textbf{0.898}\,{\tiny$\pm$0.017}
    & \cellcolor{orange!8}0.223\,{\tiny$\pm$0.019}
    & \cellcolor{teal!40}0.109\,{\tiny$\pm$0.013}
    & \cellcolor{cyan!56}0.869\,{\tiny$\pm$0.018}
    & \cellcolor{orange!0}0.242\,{\tiny$\pm$0.003}
    & \cellcolor{teal!60}\textbf{0.116}\,{\tiny$\pm$0.009} \\
\midrule
\multicolumn{16}{l}{\textit{Healthcare}} \\
\midrule
GILD
    & \cellcolor{cyan!0}0.500
    & \cellcolor{orange!60}\textbf{0.136}
    & \cellcolor{teal!60}\textbf{0.195}
    & \cellcolor{cyan!58}0.945\,{\tiny$\pm$0.004}
    & \cellcolor{orange!0}0.257\,{\tiny$\pm$0.005}
    & \cellcolor{teal!30}0.185\,{\tiny$\pm$0.006}
    & \cellcolor{cyan!60}\textbf{0.959}\,{\tiny$\pm$0.002}
    & \cellcolor{orange!5}0.247\,{\tiny$\pm$0.013}
    & \cellcolor{teal!0}0.175\,{\tiny$\pm$0.012}
    & \cellcolor{cyan!60}0.956\,{\tiny$\pm$0.006}
    & \cellcolor{orange!5}0.247\,{\tiny$\pm$0.010}
    & \cellcolor{teal!19}0.181\,{\tiny$\pm$0.014}
    & \cellcolor{cyan!58}0.947\,{\tiny$\pm$0.004}
    & \cellcolor{orange!5}0.247\,{\tiny$\pm$0.009}
    & \cellcolor{teal!17}0.181\,{\tiny$\pm$0.004} \\
ISRG
    & \cellcolor{cyan!0}0.500
    & \cellcolor{orange!60}\textbf{0.136}
    & \cellcolor{teal!60}\textbf{0.181}
    & \cellcolor{cyan!59}0.964\,{\tiny$\pm$0.010}
    & \cellcolor{orange!0}0.263\,{\tiny$\pm$0.008}
    & \cellcolor{teal!0}0.161\,{\tiny$\pm$0.004}
    & \cellcolor{cyan!60}\textbf{0.975}\,{\tiny$\pm$0.005}
    & \cellcolor{orange!5}0.251\,{\tiny$\pm$0.013}
    & \cellcolor{teal!9}0.164\,{\tiny$\pm$0.009}
    & \cellcolor{cyan!60}0.974\,{\tiny$\pm$0.004}
    & \cellcolor{orange!11}0.240\,{\tiny$\pm$0.020}
    & \cellcolor{teal!14}0.166\,{\tiny$\pm$0.006}
    & \cellcolor{cyan!59}0.970\,{\tiny$\pm$0.006}
    & \cellcolor{orange!7}0.247\,{\tiny$\pm$0.005}
    & \cellcolor{teal!13}0.165\,{\tiny$\pm$0.007} \\
RXRX
    & \cellcolor{cyan!0}0.500
    & \cellcolor{orange!46}0.209
    & \cellcolor{teal!0}0.690
    & \cellcolor{cyan!60}\textbf{0.765}\,{\tiny$\pm$0.017}
    & \cellcolor{orange!34}0.213\,{\tiny$\pm$0.008}
    & \cellcolor{teal!60}\textbf{0.725}\,{\tiny$\pm$0.025}
    & \cellcolor{cyan!48}0.710\,{\tiny$\pm$0.033}
    & \cellcolor{orange!22}0.217\,{\tiny$\pm$0.008}
    & \cellcolor{teal!0}0.689\,{\tiny$\pm$0.016}
    & \cellcolor{cyan!57}0.750\,{\tiny$\pm$0.010}
    & \cellcolor{orange!60}\textbf{0.205}\,{\tiny$\pm$0.007}
    & \cellcolor{teal!14}0.697\,{\tiny$\pm$0.022}
    & \cellcolor{cyan!56}0.746\,{\tiny$\pm$0.015}
    & \cellcolor{orange!0}0.224\,{\tiny$\pm$0.007}
    & \cellcolor{teal!7}0.694\,{\tiny$\pm$0.022} \\
\midrule
\multicolumn{16}{l}{\textit{Consumer Cyclical}} \\
\midrule
LCID
    & \cellcolor{cyan!0}0.500
    & \cellcolor{orange!44}0.253
    & \cellcolor{teal!0}0.502
    & \cellcolor{cyan!56}0.810\,{\tiny$\pm$0.004}
    & \cellcolor{orange!0}0.257\,{\tiny$\pm$0.005}
    & \cellcolor{teal!47}0.573\,{\tiny$\pm$0.017}
    & \cellcolor{cyan!58}0.821\,{\tiny$\pm$0.012}
    & \cellcolor{orange!29}0.254\,{\tiny$\pm$0.002}
    & \cellcolor{teal!60}\textbf{0.592}\,{\tiny$\pm$0.028}
    & \cellcolor{cyan!60}\textbf{0.833}\,{\tiny$\pm$0.003}
    & \cellcolor{orange!60}\textbf{0.251}\,{\tiny$\pm$0.004}
    & \cellcolor{teal!54}0.584\,{\tiny$\pm$0.037}
    & \cellcolor{cyan!59}0.827\,{\tiny$\pm$0.010}
    & \cellcolor{orange!36}0.254\,{\tiny$\pm$0.004}
    & \cellcolor{teal!45}0.569\,{\tiny$\pm$0.032} \\
SBUX
    & \cellcolor{cyan!0}0.500
    & \cellcolor{orange!60}\textbf{0.216}
    & \cellcolor{teal!0}0.266
    & \cellcolor{cyan!57}0.715\,{\tiny$\pm$0.007}
    & \cellcolor{orange!3}0.252\,{\tiny$\pm$0.002}
    & \cellcolor{teal!60}\textbf{0.472}\,{\tiny$\pm$0.012}
    & \cellcolor{cyan!59}0.720\,{\tiny$\pm$0.004}
    & \cellcolor{orange!2}0.253\,{\tiny$\pm$0.006}
    & \cellcolor{teal!54}0.452\,{\tiny$\pm$0.015}
    & \cellcolor{cyan!60}\textbf{0.725}\,{\tiny$\pm$0.007}
    & \cellcolor{orange!0}0.254\,{\tiny$\pm$0.005}
    & \cellcolor{teal!54}0.451\,{\tiny$\pm$0.010}
    & \cellcolor{cyan!54}0.704\,{\tiny$\pm$0.014}
    & \cellcolor{orange!5}0.251\,{\tiny$\pm$0.004}
    & \cellcolor{teal!57}0.462\,{\tiny$\pm$0.008} \\
\midrule
\multicolumn{16}{l}{\textit{Consumer Defensive}} \\
\midrule
COST
    & \cellcolor{cyan!0}0.500
    & \cellcolor{orange!60}\textbf{0.154}
    & \cellcolor{teal!60}\textbf{0.210}
    & \cellcolor{cyan!54}0.883\,{\tiny$\pm$0.032}
    & \cellcolor{orange!43}0.167\,{\tiny$\pm$0.006}
    & \cellcolor{teal!0}0.177\,{\tiny$\pm$0.004}
    & \cellcolor{cyan!49}0.851\,{\tiny$\pm$0.047}
    & \cellcolor{orange!0}0.199\,{\tiny$\pm$0.037}
    & \cellcolor{teal!22}0.189\,{\tiny$\pm$0.010}
    & \cellcolor{cyan!60}\textbf{0.926}\,{\tiny$\pm$0.048}
    & \cellcolor{orange!33}0.174\,{\tiny$\pm$0.012}
    & \cellcolor{teal!11}0.183\,{\tiny$\pm$0.007}
    & \cellcolor{cyan!58}0.910\,{\tiny$\pm$0.016}
    & \cellcolor{orange!7}0.193\,{\tiny$\pm$0.016}
    & \cellcolor{teal!26}0.191\,{\tiny$\pm$0.004} \\
WMT
    & \cellcolor{cyan!0}0.500
    & \cellcolor{orange!0}0.257
    & \cellcolor{teal!0}0.412
    & \cellcolor{cyan!37}0.552\,{\tiny$\pm$0.011}
    & \cellcolor{orange!60}0.243\,{\tiny$\pm$0.003}
    & \cellcolor{teal!59}0.587\,{\tiny$\pm$0.007}
    & \cellcolor{cyan!44}0.563\,{\tiny$\pm$0.017}
    & \cellcolor{orange!26}0.251\,{\tiny$\pm$0.009}
    & \cellcolor{teal!59}0.589\,{\tiny$\pm$0.011}
    & \cellcolor{cyan!60}\textbf{0.585}\,{\tiny$\pm$0.021}
    & \cellcolor{orange!55}0.244\,{\tiny$\pm$0.005}
    & \cellcolor{teal!55}0.577\,{\tiny$\pm$0.018}
    & \cellcolor{cyan!37}0.552\,{\tiny$\pm$0.008}
    & \cellcolor{orange!60}\textbf{0.243}\,{\tiny$\pm$0.004}
    & \cellcolor{teal!60}\textbf{0.591}\,{\tiny$\pm$0.007} \\
\midrule
\textbf{Average}
    & \cellcolor{cyan!0}0.500
    & \cellcolor{orange!60}\textbf{0.186}
    & \cellcolor{teal!0}0.330
    & \cellcolor{cyan!57}0.793\,{\tiny$\pm$0.005}
    & \cellcolor{orange!2}0.237\,{\tiny$\pm$0.002}
    & \cellcolor{teal!60}\textbf{0.395}\,{\tiny$\pm$0.005}
    & \cellcolor{cyan!56}0.789\,{\tiny$\pm$0.003}
    & \cellcolor{orange!0}0.240\,{\tiny$\pm$0.006}
    & \cellcolor{teal!54}0.389\,{\tiny$\pm$0.008}
    & \cellcolor{cyan!60}\textbf{0.808}\,{\tiny$\pm$0.003}
    & \cellcolor{orange!10}0.231\,{\tiny$\pm$0.006}
    & \cellcolor{teal!54}0.388\,{\tiny$\pm$0.010}
    & \cellcolor{cyan!56}0.786\,{\tiny$\pm$0.002}
    & \cellcolor{orange!2}0.238\,{\tiny$\pm$0.002}
    & \cellcolor{teal!55}0.389\,{\tiny$\pm$0.007} \\
\bottomrule
\end{tabular}%
}
\end{table*}

\subsection{Inference Latency and Hardware Profiling}
\begin{figure}[t]
    \centering
    \begin{minipage}{\linewidth}
        \centering
        \includegraphics[width=0.9\linewidth]{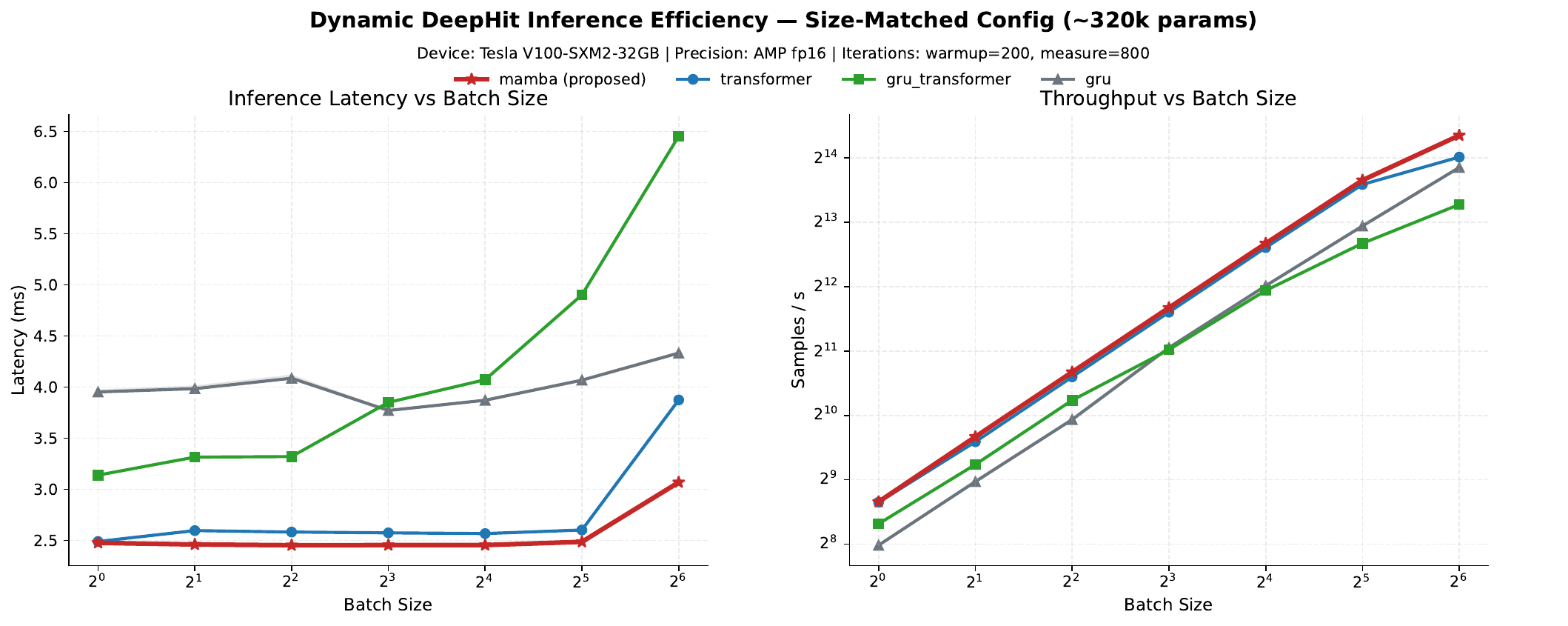}
        \subcaption{Untuned (size-matched) models.}
        \label{fig:latency_profiling}
    \end{minipage}

    \vspace{0.4cm}

    \begin{minipage}{\linewidth}
        \centering
        \includegraphics[width=0.9\linewidth]{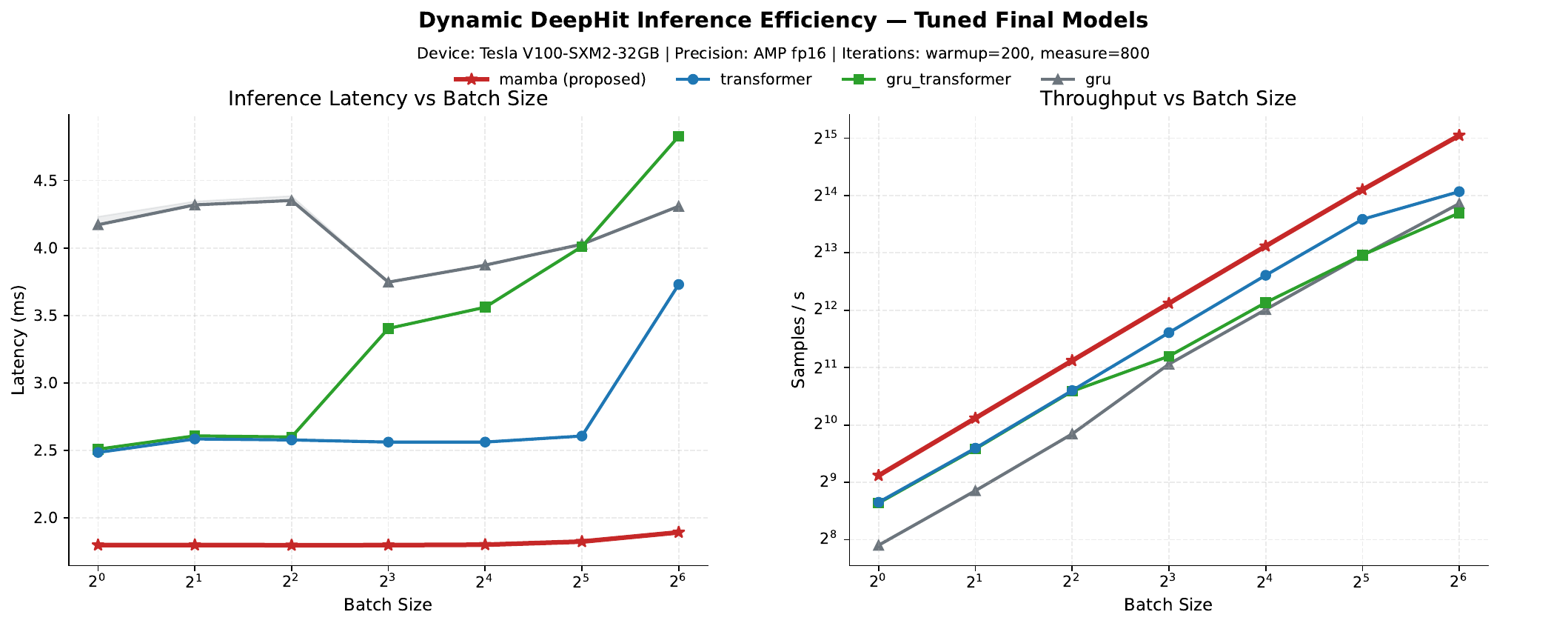}
        \subcaption{Final tuned models.}
        \label{fig:latency_profiling_tuned}
    \end{minipage}
    \caption{Inference latency and throughput vs.\ batch size
    ($B \in \{1,2,4,8,16,32,64\}$) at sequence length $L=500$.}
    \label{fig:latency_all}
\end{figure}

Latency at ultra-small batch sizes---reflecting concurrently active orders---is the critical HFT operational constraint. We profile on an NVIDIA Tesla V100-SXM2 (32GB) with PyTorch 2.10.0 and CUDA 12.8, evaluating sequences of length $L=500$ with $D=34$ features (including the padding mask). Execution times use synchronized CUDA events over 800 iterations (after 200 warmup) under \texttt{torch.inference\_mode()} with AMP FP16 and cuDNN benchmarking.
Mamba is consistently fastest across both configurations (Figures~\ref{fig:latency_profiling},~\ref{fig:latency_profiling_tuned}). Size-matched, it ties the Transformer at $B{=}1$ ($\approx$2.5\,ms, vs.\ $\approx$4.0\,ms for GRU) and stays ahead at $B{=}64$ ($\approx$3.1\,ms vs.\ $\approx$3.9$/$6.5\,ms). Tuned, the gap widens: $\approx$1.8\,ms at $B{=}1$ (28\% faster than Transformer, $>$100\% faster than GRU) and near-constant to $B{=}64$ ($\approx$1.9\,ms vs.\ $\approx$3.7$/$4.8\,ms). Throughput follows the same pattern. This sweep varies batch size at fixed $L$, so it measures behavior under concurrent load rather than the asymptotic $\mathcal{O}(L)$ versus $\mathcal{O}(L^2)$ separation; at $B{=}1$ these figures are substantially fixed overhead, consistent with the size-matched Mamba and Transformer tying.\footnote{These V100 figures are comparative benchmarks, not production metrics---true HFT relies on microsecond-to-nanosecond FPGA/ASIC engines~\cite{aldridge2013}.}

\subsection{Backtest Methodology and Performance}
\label{sec:backtest}

We evaluate whether dynamic survival predictions translate into executable decisions in an HFT setting via a passive-order backtest. At each candidate order time the strategy observes the standardized LOB window used for training and computes the toxic cumulative incidence \(\hat{\mathcal{F}}_{\mathrm{tox}}(t_h)\); a unit limit order is submitted only if this falls below a threshold \(\theta_{\mathrm{tox}}\), and while it remains live the rule is re-evaluated every 50 snapshots, a breach triggering cancellation---a one-threshold policy aligned with the competing-risks head rather than a post-hoc classifier. Per ticker--encoder pair, \((\theta_{\mathrm{tox}},t_h)\) is grid-searched on the first 4,000 test-period orders and frozen for the next 5,000, minimizing mean toxic cost in bps: for filled orders, the signed adverse move from the simulated fill price to the post-fill reference mid at the stock-specific markout horizon \(W\) used for labeling. This objective reflects the HFT passive-order-management use case, where the policy primarily seeks to avoid adverse-selection losses on executed quotes. To prevent trivial improvement through excessive cancellation, we require a \(60\%\) minimum realized fill rate. The always-place baseline submits every order and never cancels, disabling both entry filter and cancellation rule, so gains reflect the combined policy rather than either channel alone.

\begin{figure}[htbp]
    \centering
    \includegraphics[width=0.9\linewidth]{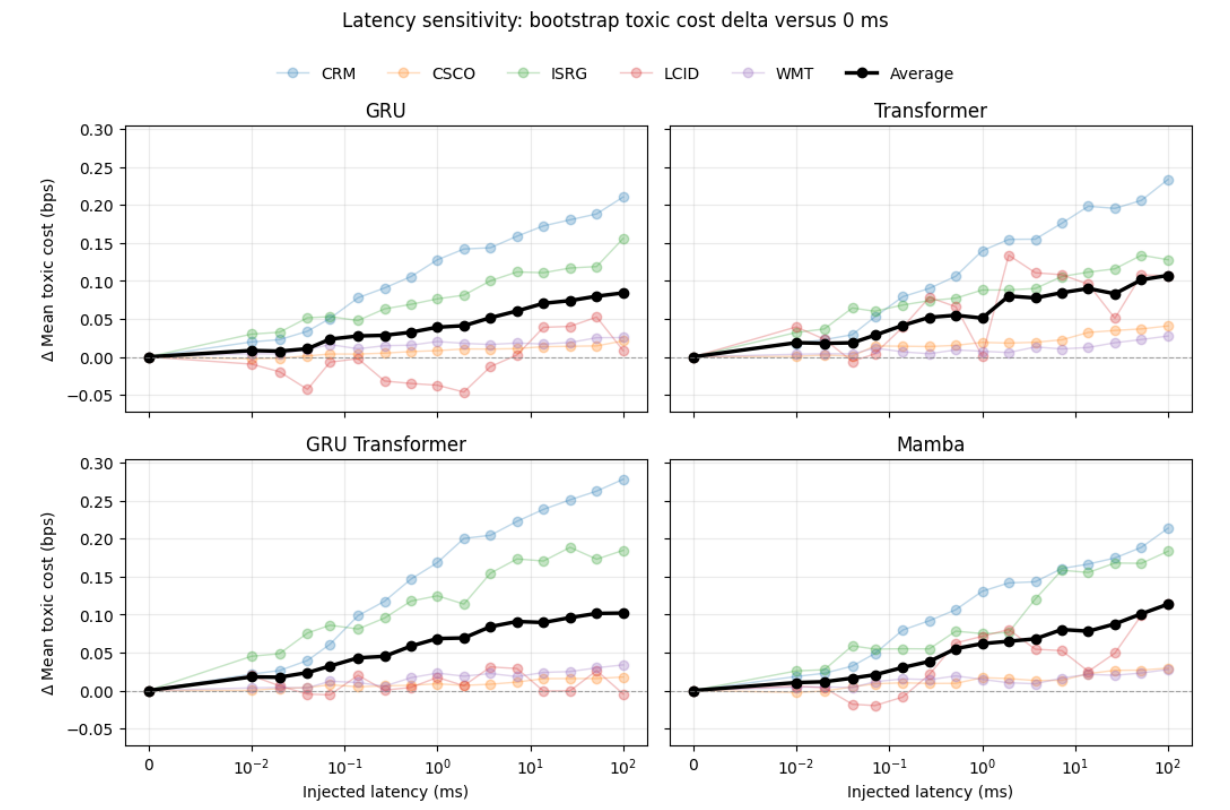}
    \caption{Raw-replay latency sensitivity, measured as bootstrap mean
    toxic-cost change relative to zero latency.}
    \label{fig:latency_sensitivity_toxic_cost}
\end{figure}

A raw-replay latency experiment replays MBO messages to reconstruct the book, inserts a fixed delay between model observation and order placement, and queues the virtual order in the delayed state, so fills and reference prices come from the replayed book with model parameters fixed. Figure~\ref{fig:latency_sensitivity_toxic_cost} shows that mean toxic cost generally increases with injected latency across all encoders, but with substantial ticker heterogeneity and no uniform encoder ordering, identifying stale-state latency as a system-level rather than architecture-specific execution risk.

\begin{figure}[htbp]
    \centering
    \includegraphics[width=0.9\linewidth]{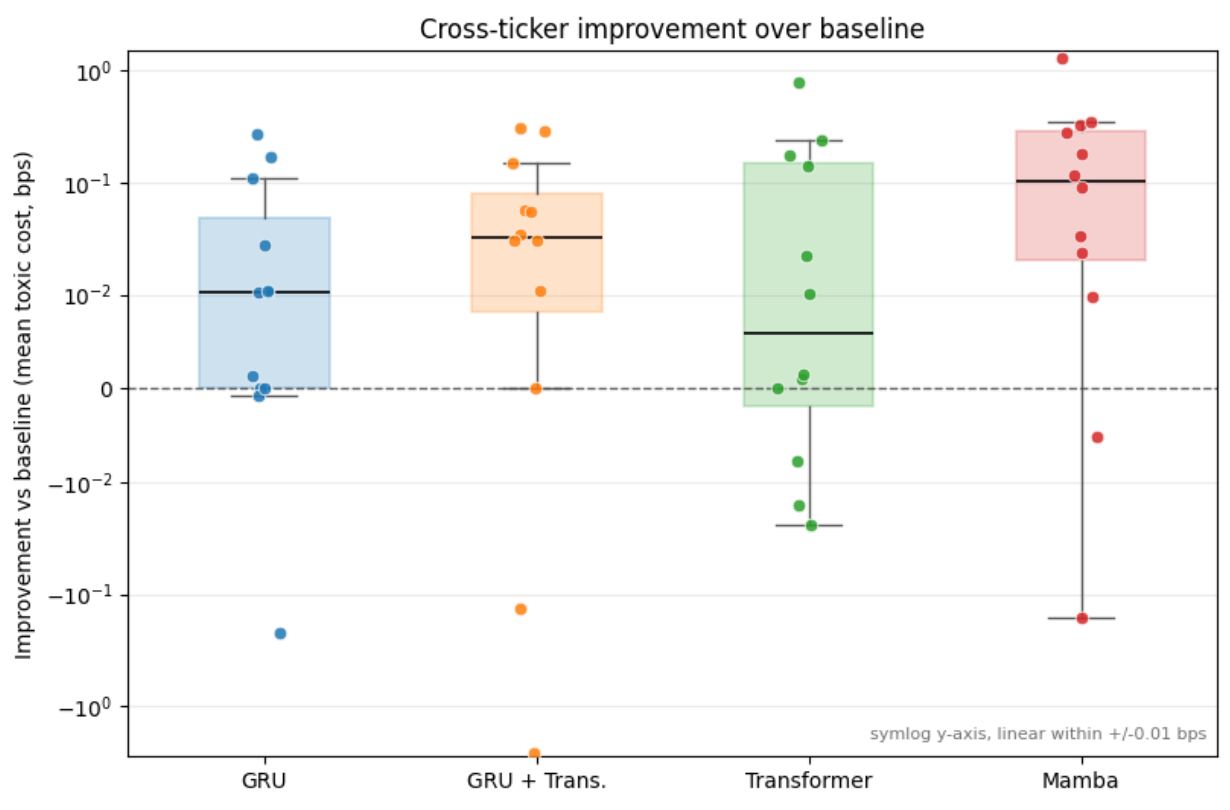}
    \caption{Final held-out improvement over the always-place baseline in
    bootstrap mean toxic cost.}
    \label{fig:final_eval_box_plot}
\end{figure}

In the final held-out backtest (Figure~\ref{fig:final_eval_box_plot}), Mamba attains the largest average reduction in bootstrap mean toxic cost (0.210 bps), improving on the baseline for 10 of 12 stocks; a one-sided paired sign-flip test over ticker-level improvements is significant after Holm correction (\(p=0.0459\)), as are pairwise tests against each other encoder under Holm correction over the three Mamba comparisons (\(p \le 0.0479\)). All four DeepHit policies show positive median improvement over always-place, supporting the value of explicitly modeling toxic fill incidence independently of encoder choice.

\section{Conclusion}
We presented a dynamic competing-risks survival framework for limit order execution that jointly models fill timing and adverse selection, re-evaluated as the book updates, and compared four sequence encoders within it across 12 NASDAQ stocks. All four substantially improve fill-timing discrimination over the uninformed baseline (\(C^{td}\): \(0.500 \rightarrow 0.786\)--\(0.808\)), while toxicity detection is horizon-bounded: gains are large at short markout horizons but absent where a long horizon coincides with a scarce toxic class (ISRG, COST, GILD). No encoder leads on both co-primary metrics. At the level of the loss the trade-off is well resolved---across our 25 Stage-1 configurations (\S\ref{app:stage1_loss_weights}), \(C^{td}\) and PR-AUC rankings are inversely correlated (\(\rho = -0.802\), \(p < 0.001\))---though whether it also governs the architectural ordering is underpowered at four encoders. Since predictive accuracy does not separate them, the deciding criteria are operational: latency at small batch sizes reflecting concurrently active orders, and realized execution quality.

Operationally, Mamba remains a favorable candidate, combining the lowest inference latency with the largest average toxic-cost reduction (\(0.210\,\)bps). This backtest lead does not mirror the predictive ranking---Mamba ranks last on average \(C^{td}\), while PR-AUC differences among the leading encoders are not statistically resolved---showing that discrimination metrics alone need not determine realized execution quality under a thresholded HFT order-management policy. Injected latency, meanwhile, generally worsens toxic cost for every encoder, with substantial ticker heterogeneity and no uniform architecture ordering. Mamba's advantage therefore lies in low inference cost and held-out execution performance, not intrinsic robustness to stale LOB state.

\paragraph{Limitations and future work.} The model assumes order entry exclusively at the best bid or ask; whether learned dynamics transfer to deeper queue positions remains open, as does robustness across broader market regimes, asset classes, and data periods.

\bibliographystyle{ACM-Reference-Format}
\bibliography{references}
\appendix

\section{Ablation Studies}
\label{app:ablation}
\subsection{Limit Order Book Representation}
\label{app:ablation_representation}
We compare three LOB representations. \emph{Standard order flow} uses raw absolute prices and volumes at each level. \emph{Centered order flow} replaces prices with deviations from the mid-price \(p_{\text{mid}} = (p^{(a)}_1 + p^{(b)}_1)/2\): each level is $(\tilde{p}_l, v_l)$ with $\tilde{p}_l = p_l - p_{\text{mid}}$, missing prices filled from the highest available level and missing volumes zero-padded. \emph{Market-depth}~\cite{wu2022} instead encodes, on a message clock ($t$ = snapshot index, every $M{=}15$ messages), the cumulative signed volume $x \in \mathbb{R}^{N \times (2W+1)}$ at snapshot $t{-}N{+}n$ and price level $p(t) - W\Delta p + i$, summed along each side. We ablate all three under the fixed Stage-1 configuration (Table~\ref{tab:stage1_hyperparameters}), holding $(\alpha,\beta)$ constant.
\begin{table}[htbp]
\caption{Ablation results comparing LOB representations, averaged across 2
seeds, 3 stocks, and 4 models. Note that the metrics are weak because toxicity features are not used.}
\label{tab:representation_ablation}
\begin{tabular}{lccc}
\toprule
Representation & $C^{td}$ $\uparrow$ & PR-AUC $\uparrow$ & Avg. rank $\downarrow$ \\
\midrule
Standard order flow             & \textbf{0.5292} & 0.4234          & \textbf{1.5} \\
Centered order flow             & 0.5209          & 0.4198          & 2.5 \\
Market-depth~\cite{wu2022}      & 0.5172          & \textbf{0.4244} & 2.0 \\
\bottomrule
\end{tabular}
\end{table}
Standard order flow attains the best average rank; we adopt it for all subsequent experiments.

\subsection{Toxicity Features}
\label{app:toxicity_features}

At each of the $T$ snapshots in the lookback window we compute 13 scalar features across seven categories, yielding a raw $(T,13)$ time series. Using sorted bid prices $p_1^{(b)} \geq p_2^{(b)} \geq \cdots$ and ask prices $p_1^{(a)} \leq p_2^{(a)} \leq \cdots$ with sizes $q^{(b)}_l, q^{(a)}_l$, mid-price $m = (p_1^{(b)} + p_1^{(a)})/2$, depth $L=5$, snapshot inter-arrival $\Delta t$, and volume-ahead $v_\text{ahead}$, the features are defined in Table~\ref{tab:toxicity_features}.

\begin{table}[htbp]
\caption{Toxicity feature set.}
\label{tab:toxicity_features}
\footnotesize
\setcounter{rowidx}{0}
\begin{tabular}{>{\stepcounter{rowidx}\arabic{rowidx}}p{0.03\linewidth}
                p{0.32\linewidth} p{0.14\linewidth} p{0.36\linewidth}}
\toprule
\multicolumn{1}{p{0.03\linewidth}}{\textbf{\#}}
  & \textbf{Feature} & \textbf{Category} & \textbf{Definition} \\
\midrule
 & \texttt{spread\_relative}       & Spread        & $\log\!\left(1 + \frac{p_1^{(a)} - p_1^{(b)}}{m}\right)$ \\
\midrule
 & \texttt{imbalance\_tob}         & ToB Imbalance & $\frac{q^{(b)}_1 - q^{(a)}_1}{q^{(b)}_1 + q^{(a)}_1}$ \\
\midrule
 & \texttt{depth\_imbalance}       & Depth         & $\frac{\sum q^{(b)}_l - \sum q^{(a)}_l}{\sum q^{(b)}_l + \sum q^{(a)}_l}$ \\
 & \texttt{weighted\_imbalance}    & Depth         & $\frac{\tilde{Q}^{(b)} - \tilde{Q}^{(a)}}{\tilde{Q}^{(b)} + \tilde{Q}^{(a)}}$ \\
 & \texttt{total\_weighted\_}\allowbreak\texttt{volume} & Depth & $\log(1 + \tilde{Q}^{(b)} + \tilde{Q}^{(a)})$ \\
\midrule
 & \texttt{tob\_concentration}     & Liquidity     & $\frac{q^{(b)}_1 + q^{(a)}_1}{\sum q^{(b)}_l + \sum q^{(a)}_l}$ \\
 & \texttt{volume\_cv}             & Liquidity     & $\sigma_q / \bar{q}$ \\
\midrule
 & \texttt{microprice\_offset}     & Microprice    & $(\mu - m)/m$ \\
\midrule
 & \texttt{significant\_bid\_}\allowbreak\texttt{levels} & Book Shape & $|\{l: q^{(b)}_l \geq 0.1(\cdot)\}|$ \\
 & \texttt{significant\_ask\_}\allowbreak\texttt{levels} & Book Shape & $|\{l: q^{(a)}_l \geq 0.1(\cdot)\}|$ \\
\midrule
 & \texttt{time\_delta\_ms}        & Time          & $\log(1 + \Delta t)$ \\
\midrule
 & \texttt{queue\_position}        & Queue         & $\log(1 + v_\text{ahead})$ \\
\midrule
 & \texttt{side}                   & Side          & $1$ if bid, else $0$ \\
\bottomrule
\end{tabular}
\end{table}

\begin{figure}[htbp]
    \centering
    \includegraphics[width=0.9\linewidth]{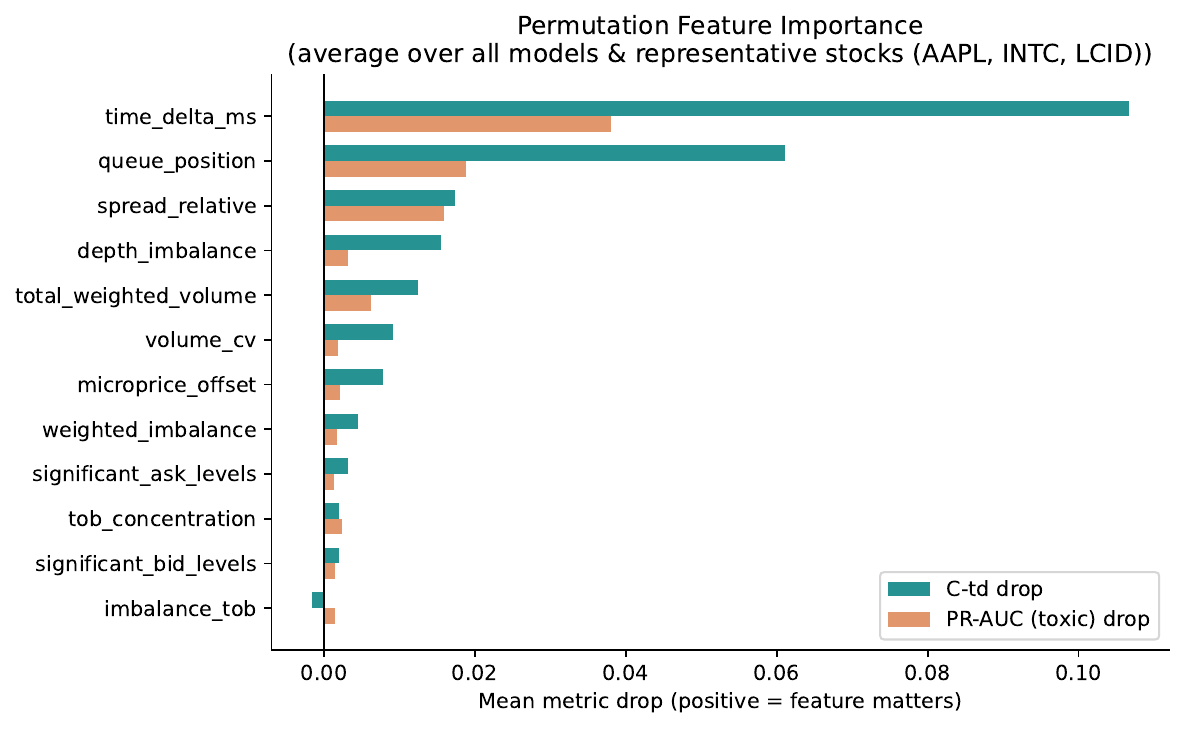}
    \caption{Permutation feature importance averaged over all models and
    representative stocks.}
    \label{fig:feature_importance}
\end{figure}

We assess feature contribution by permutation importance on the held-out test set with the final trained model: each feature is shuffled across samples in turn, and the resulting drop from the unperturbed baseline is its importance, averaged over two seeds. Figure~\ref{fig:feature_importance} shows a clear hierarchy. \texttt{time\_delta\_ms} dominates ($\mathcal{C}^{td}$ $-0.11$, PR-AUC $-0.037$), followed by \texttt{queue\_position} ($-0.062$, $-0.020$); \texttt{spread\_relative} and \texttt{depth\_imbalance} contribute comparably, and the rest degrade performance only marginally.

\section{Hyperparameter Search}
\label{app:hyperparameter_search}

\subsection{Stage 1: Loss Function Weight Grid Search}
\label{app:stage1_loss_weights}

The training loss is $\mathcal{L}_{\text{total}} = \mathcal{L}_1 + \alpha\mathcal{L}_2 + \beta\mathcal{L}_3$ ($\mathcal{L}_1$: cause-specific NLL; $\mathcal{L}_2$: pairwise ranking, bandwidth $\sigma=0.1$; $\mathcal{L}_3$: auxiliary next-step masked MSE), with $\alpha,\beta \geq 0$ tuned over a $5\times5$ grid $\mathcal{G}$ (Table~\ref{tab:stage1_results}). Each of the 25 configurations is run under three seeds \{4718, 4819, 4920\} and three stocks \{AAPL, INTC, LCID\}, chosen for diverse characteristics (Table~\ref{tab:stock_characteristics})---225 runs per model; fixed, size-matched hyperparameters are in Table~\ref{tab:stage1_hyperparameters}. Configurations are scored by mean validation $\overline{C}^{td}$ and $\overline{\text{PR-AUC}}$ across seeds, stocks, and all four architectures, ranked ($r_C$, $r_P$; rank~1 best), and selected as $(\alpha^{*}, \beta^{*}) = \arg\min_{(\alpha,\beta)\in\mathcal{G}} \bar{r}$ with $\bar{r} = \tfrac{1}{2}(r_{C} + r_{P})$; ties are broken by $|r_{C} - r_{P}|$ to favor configurations consistent across both metrics.

\begin{table}[t]
\centering
\footnotesize
\setlength{\tabcolsep}{3pt}
\renewcommand{\arraystretch}{0.9}
\resizebox{\columnwidth}{!}{%
\begin{tabular}{r *{5}{c} | *{5}{c} | *{5}{c}}
\toprule
& \multicolumn{5}{c}{Class-weighted $C^{td}$ $\uparrow$}
& \multicolumn{5}{c}{PR-AUC $\uparrow$}
& \multicolumn{5}{c}{Avg.\ rank $\downarrow$} \\
\cmidrule(lr){2-6}\cmidrule(lr){7-11}\cmidrule(lr){12-16}
$\alpha$ & .00 & .05 & .10 & .20 & .40
         & .00 & .05 & .10 & .20 & .40
         & .00 & .05 & .10 & .20 & .40 \\
\midrule
 0.5
  & \cellcolor{cyan!1}.6168 & \cellcolor{cyan!1}.6165 & \cellcolor{cyan!0}.6150
  & \cellcolor{cyan!14}.6383 & \cellcolor{cyan!12}.6340
  & \cellcolor{teal!34}.4844 & \cellcolor{teal!60}.4978 & \cellcolor{teal!53}.4941
  & \cellcolor{teal!37}.4862 & \cellcolor{teal!56}.4960
  & \cellcolor{orange!16}15.0 & \cellcolor{orange!32}12.5 & \cellcolor{orange!22}14.0
  & \cellcolor{orange!25}13.5 & \cellcolor{orange!35}12.0 \\
 1.0
  & \cellcolor{cyan!17}.6431 & \cellcolor{cyan!15}.6399 & \cellcolor{cyan!17}.6430
  & \cellcolor{cyan!16}.6413 & \cellcolor{cyan!19}.6449
  & \cellcolor{teal!39}.4871 & \cellcolor{teal!38}.4867 & \cellcolor{teal!31}.4828
  & \cellcolor{teal!22}.4781 & \cellcolor{teal!31}.4826
  & \cellcolor{orange!44}10.5 & \cellcolor{orange!32}12.5 & \cellcolor{orange!28}13.0
  & \cellcolor{orange!16}15.0 & \cellcolor{orange!32}12.5 \\
 2.0
  & \cellcolor{cyan!38}.6769 & \cellcolor{cyan!39}.6776 & \cellcolor{cyan!42}.6821
  & \cellcolor{cyan!37}.6753 & \cellcolor{cyan!36}.6733
  & \cellcolor{teal!17}.4754 & \cellcolor{teal!1}.4676 & \cellcolor{teal!25}.4798
  & \cellcolor{teal!20}.4770 & \cellcolor{teal!20}.4772
  & \cellcolor{orange!28}13.0 & \cellcolor{orange!3}17.0 & \cellcolor{orange!51}9.5
  & \cellcolor{orange!28}13.0 & \cellcolor{orange!25}13.5 \\
 4.0
  & \cellcolor{cyan!43}.6841 & \cellcolor{cyan!38}.6757 & \cellcolor{cyan!53}.7012
  & \cellcolor{cyan!55}\textbf{.7041} & \cellcolor{cyan!46}.6893
  & \cellcolor{teal!0}.4668 & \cellcolor{teal!13}.4734 & \cellcolor{teal!10}.4721
  & \cellcolor{teal!19}\textbf{.4767} & \cellcolor{teal!14}.4740
  & \cellcolor{orange!6}16.5 & \cellcolor{orange!16}15.0 & \cellcolor{orange!38}11.5
  & \cellcolor{orange!60}\textbf{8.0} & \cellcolor{orange!38}11.5 \\
 8.0
  & \cellcolor{cyan!47}.6911 & \cellcolor{cyan!37}.6745 & \cellcolor{cyan!51}.6978
  & \cellcolor{cyan!46}.6899 & \cellcolor{cyan!60}.7120
  & \cellcolor{teal!4}.4687 & \cellcolor{teal!5}.4694 & \cellcolor{teal!3}.4683
  & \cellcolor{teal!13}.4734 & \cellcolor{teal!14}.4739
  & \cellcolor{orange!25}13.5 & \cellcolor{orange!0}17.5 & \cellcolor{orange!25}13.5
  & \cellcolor{orange!32}12.5 & \cellcolor{orange!54}9.0 \\
\bottomrule
\end{tabular}%
}
\caption{Stage~1 loss-weight grid search ($\beta$ varies across columns, $\alpha$ across rows).}
\label{tab:stage1_results}
\end{table}

Table~\ref{tab:stage1_results} yields $(\alpha^*,\beta^*)=(4.0,0.2)$, fixed for later stages. The Spearman correlation between weighted $C^{td}$ and PR-AUC rankings is $r=-0.802$ ($p=10^{-6}$). We read this as a property of the loss surface in $\alpha$---the ranking term trading concordance against minority-class likelihood---which motivates treating both as co-primary.

\begin{table}[htbp]
\centering
\footnotesize
\caption{Hyperparameter configuration used in stage 1.}
\label{tab:stage1_hyperparameters}

\resizebox{\columnwidth}{!}{%
\begin{tabular}{l l | l l}
\toprule
\textbf{Stocks:} & \{AAPL, INTC, LCID\} & \textbf{Learning rate:} & $5\!\times\!10^{-4}$ \\
\textbf{Subsampling:} & \makecell[l]{30\% orders, 100\\steps per order} & \textbf{LR schedule:} & \makecell[l]{Cosine\\$(\eta_{\min}=5\!\times\!10^{-5})$} \\
\textbf{Orders per batch:} & 16 & \textbf{Eval.\ batch:} & 128 \\
\textbf{Epochs:} & 5 & \textbf{Ranking $\sigma$:} & 0.1 \\
\textbf{FC dropout:} & 0.2 & \textbf{Seeds:} & \{4718, 4819, 4920\} \\
\midrule
\multicolumn{4}{p{0.9\columnwidth}}{\textbf{Shared aggregation:} Masked attention pooling with residual skip.} \\
\bottomrule
\end{tabular}%
}

\smallskip
\textbf{Model-Specific Hyperparameters}\par
\resizebox{\columnwidth}{!}{%
\begin{tabular}{l c c c c}
\toprule
\textbf{Parameter} & \textbf{GRU} & \textbf{Trans.} & \textbf{GRU-Trans.} & \textbf{Mamba} \\
\midrule
Hidden size & 136 & 128 & 96 & 128 \\
Core layers & 2 GRU & 2 Enc. & 2 GRU, 2 Enc. & 2 Mamba \\
Attention heads & -- & 4 & 4 & -- \\
FF dimension & -- & 80 & 80 & -- \\
$d_{\text{state}}$ & -- & -- & -- & 16 \\
$d_{\text{conv}}$ & -- & -- & -- & 4 \\
Expand factor & -- & -- & -- & 2 \\
Block dropout & 0.2 & 0.1 & 0.2 (G), 0.1 (T) & 0.15 \\
FC hidden dim.\ & 128 & 128 & 128 & 128 \\
\midrule
Params & 318{,}485 & 326{,}269 & 328{,}093 & 321{,}245 \\
\bottomrule
\end{tabular}%
}
\end{table}

\subsection{Stage 2: Model Architecture Grid Search}
\label{app:stage2_model_architecture}

Reusing the Stage-1 protocol, we grid-search hidden size, depth, and architecture-specific parameters under a parameter budget of $[2\times10^5, 5\times10^5]$. Of 510 candidates, 169 fit: 7 GRU, 51 GRU--Transformer, 45 Transformer, 66 Mamba, reflecting differing tunable-parameter counts. The top configurations per backbone are in Table~\ref{tab:stage2_results}.

\begin{table}[h!]
\centering
\resizebox{\columnwidth}{!}{%
\begin{tabular}{l cc ccccc ccc}
\toprule
& \multicolumn{2}{c}{Common}
& \multicolumn{5}{c}{Model-Specific}
& \multicolumn{3}{c}{Metrics} \\
\cmidrule(lr){2-3}\cmidrule(lr){4-8}\cmidrule(lr){9-11}
Config & Params & Hidden & Layers & Heads & FF ratio
       & $d_{\text{state}}$ & $d_{\text{conv}}$/Exp
       & $C^{td}$ & PR-AUC & Rank $\downarrow$ \\
\midrule
\multicolumn{11}{l}{\textit{GRU}} \\
\midrule
Config 1 & 486k & 160 & 2 GRU & -- & -- & -- & --
  & \cellcolor{cyan!49}0.709 & \cellcolor{teal!80}\textbf{0.481} & \cellcolor{orange!80}\textbf{2.0} \\
Config 2 & 331k & 160 & 1 GRU & -- & -- & -- & --
  & \cellcolor{cyan!80}\textbf{0.735} & \cellcolor{teal!0}0.438 & \cellcolor{orange!20}3.5 \\
Config 3 & 218k & 128 & 1 GRU & -- & -- & -- & --
  & \cellcolor{cyan!36}0.698 & \cellcolor{teal!26}0.452 & \cellcolor{orange!20}3.5 \\
\midrule
\multicolumn{11}{l}{\textit{Transformer}} \\
\midrule
Config 1 & 270k & 96 & 2 Enc. & 4 & 2 & -- & --
  & \cellcolor{cyan!32}0.706 & \cellcolor{teal!80}\textbf{0.475} & \cellcolor{orange!80}\textbf{3.0} \\
Config 2 & 419k & 96 & 4 Enc. & 2 & 2 & -- & --
  & \cellcolor{cyan!18}0.701 & \cellcolor{teal!48}0.470 & \cellcolor{orange!44}5.0 \\
Config 3 & 213k & 96 & 1 Enc. & 4 & 3 & -- & --
  & \cellcolor{cyan!80}\textbf{0.725} & \cellcolor{teal!0}0.462 & \cellcolor{orange!9}7.0 \\
\midrule
\multicolumn{11}{l}{\textit{GRU-Transformer}} \\
\midrule
Config 1 & 307k & 96 & 2G, 1T & 2 & 2 & -- & --
  & \cellcolor{cyan!80}\textbf{0.705} & \cellcolor{teal!63}0.482 & \cellcolor{orange!80}\textbf{3.5} \\
Config 2 & 202k & 64 & 2G, 2T & 8 & 3 & -- & --
  & \cellcolor{cyan!71}0.701 & \cellcolor{teal!0}0.466 & \cellcolor{orange!5}10.5 \\
\midrule
\multicolumn{11}{l}{\textit{Mamba}} \\
\midrule
Config 1 & 285k & 144 & 1 Mamba & -- & -- & 8 & 4/2
  & \cellcolor{cyan!80}\textbf{0.728} & \cellcolor{teal!80}\textbf{0.484} & \cellcolor{orange!80}\textbf{2.0} \\
Config 2 & 227k &  96 & 2 Mamba & -- & -- & 32 & 4/2
  & \cellcolor{cyan!4}0.718 & \cellcolor{teal!58}0.480 & \cellcolor{orange!45}5.5 \\
Config 3 & 291k & 144 & 1 Mamba & -- & -- & 16 & 2/2
  & \cellcolor{cyan!22}0.721 & \cellcolor{teal!21}0.473 & \cellcolor{orange!40}6.0 \\
\bottomrule
\end{tabular}%
}
\caption{Stage~2 architecture grid search (top configs per backbone). \textbf{Bold}:
best per metric per backbone.}
\label{tab:stage2_results}
\end{table}

\subsection{Stage 3: Learning Rate Grid Search}
\label{app:stage3_lr}

\begin{table*}[t]
\centering
\footnotesize
\resizebox{\textwidth}{!}{%
\begin{tabular}{r ccc ccc ccc ccc}
\toprule
$\eta_{\max}$ ($\times10^{-4}$)  & \multicolumn{3}{c}{GRU}  & \multicolumn{3}{c}{Transformer}  & \multicolumn{3}{c}{GRU-Transformer}  & \multicolumn{3}{c}{Mamba} \\
\cmidrule(lr){2-4}\cmidrule(lr){5-7}\cmidrule(lr){8-10}\cmidrule(lr){11-13}
  & \makecell{Weighted\\$C^{td}$} & \makecell{PR-\\AUC} & \makecell{Avg.\ rank $\downarrow$\\(rank\,1\,=\,best)}  & \makecell{Weighted\\$C^{td}$} & \makecell{PR-\\AUC} & \makecell{Avg.\ rank $\downarrow$\\(rank\,1\,=\,best)}  & \makecell{Weighted\\$C^{td}$} & \makecell{PR-\\AUC} & \makecell{Avg.\ rank $\downarrow$\\(rank\,1\,=\,best)}  & \makecell{Weighted\\$C^{td}$} & \makecell{PR-\\AUC} & \makecell{Avg.\ rank $\downarrow$\\(rank\,1\,=\,best)} \\
\midrule
0.02 & \cellcolor{cyan!50}0.721 & \cellcolor{teal!37}0.482 & \multicolumn{1}{c|}{\cellcolor{orange!40}3.0} & \cellcolor{cyan!13}0.591 & \cellcolor{teal!19}0.458 & \multicolumn{1}{c|}{\cellcolor{orange!20}4.0} & \cellcolor{cyan!54}0.746 & \cellcolor{teal!21}0.469 & \multicolumn{1}{c|}{\cellcolor{orange!40}3.0} & \cellcolor{cyan!57}0.705 & \cellcolor{teal!0}0.491 & \cellcolor{orange!0}3.0 \\
0.1 & \cellcolor{cyan!60}\textbf{0.757} & \cellcolor{teal!44}\textbf{0.492} & \multicolumn{1}{c|}{\cellcolor{orange!60}\textbf{2.0}} & \cellcolor{cyan!60}0.749 & \cellcolor{teal!38}0.487 & \multicolumn{1}{c|}{\cellcolor{orange!60}2.0} & \cellcolor{cyan!60}\textbf{0.771} & \cellcolor{teal!42}\textbf{0.493} & \multicolumn{1}{c|}{\cellcolor{orange!60}\textbf{2.0}} & \cellcolor{cyan!60}\textbf{0.745} & \cellcolor{teal!43}\textbf{0.500} & \cellcolor{orange!60}\textbf{1.5} \\
1 & \cellcolor{cyan!37}0.672 & \cellcolor{teal!45}0.494 & \multicolumn{1}{c|}{\cellcolor{orange!40}3.0} & \cellcolor{cyan!39}\textbf{0.679} & \cellcolor{teal!39}\textbf{0.489} & \multicolumn{1}{c|}{\cellcolor{orange!60}\textbf{2.0}} & \cellcolor{cyan!37}0.674 & \cellcolor{teal!53}0.505 & \multicolumn{1}{c|}{\cellcolor{orange!50}2.5} & \cellcolor{cyan!54}0.674 & \cellcolor{teal!25}0.497 & \cellcolor{orange!0}3.0 \\
5 & \cellcolor{cyan!39}0.679 & \cellcolor{teal!60}0.517 & \multicolumn{1}{c|}{\cellcolor{orange!60}2.0} & \cellcolor{cyan!26}0.634 & \cellcolor{teal!60}0.521 & \multicolumn{1}{c|}{\cellcolor{orange!60}2.0} & \cellcolor{cyan!36}0.669 & \cellcolor{teal!60}0.513 & \multicolumn{1}{c|}{\cellcolor{orange!50}2.5} & \cellcolor{cyan!52}0.643 & \cellcolor{teal!60}0.504 & \cellcolor{orange!20}2.5 \\
25 & \cellcolor{cyan!0}0.533 & \cellcolor{teal!0}0.424 & \multicolumn{1}{c|}{\cellcolor{orange!0}5.0} & \cellcolor{cyan!0}0.546 & \cellcolor{teal!0}0.430 & \multicolumn{1}{c|}{\cellcolor{orange!0}5.0} & \cellcolor{cyan!0}0.515 & \cellcolor{teal!0}0.445 & \multicolumn{1}{c|}{\cellcolor{orange!0}5.0} & \cellcolor{cyan!0}0.000 & --- & --- \\
\bottomrule
\end{tabular}%
}
\caption{Stage~3 hyperparameter grid search ($N_{\max}=30$). \textbf{Bold} denotes the best configuration per architecture. Mamba is unstable at $\eta_{\max}=2.5\times10^{-3}$.}
\label{tab:stage3_results}
\end{table*}

Cosine annealing decays the learning rate from $\eta_{\max}$ to $\eta_{\min}=\eta_{\max}/10$ over $N_{\max}=30$ epochs. We search $\eta_{\max} \in \{0.02, 0.1, 1, 5, 25\}\times 10^{-4}$ (Table~\ref{tab:stage3_results}) with early-stopping patience $P = \lceil 0.2\,N_{\max} \rceil = 6$ on validation $\mathcal{L}_{\text{total}}$, a proxy for both co-primary metrics since $(\alpha^*,\beta^*)=(4.0,0.2)$ was fixed in Stage~1. Selection uses the same average-rank rule (\S\ref{app:stage1_loss_weights}). Because early stopping and configuration selection share the validation set, the Stage-3 metrics in Table~\ref{tab:stage3_results} are optimistically biased; the test-set results in Table~\ref{tab:dynamic_heatmap_seeds} are unaffected. The optimal $\eta_{\max}=1\times 10^{-4}$ for Transformer and $1\times 10^{-5}$ for all others.

\section{Reproducibility} 
\label{sec:reproducibility}
A code repository containing training pipelines, evaluation scripts, and configuration files is available at \url{https://github.com/angus4718/lob-deep-survival-analysis}.

\end{document}